%% file: main.tex
\documentclass[conference]{IEEEtran}

\usepackage{cite}

\usepackage{amsmath}
\usepackage{seqsplit}
\usepackage[hyphens]{url}
\usepackage{colortbl}
\usepackage{makecell}
\usepackage{booktabs}
\usepackage{multirow}

\usepackage{tikz}
\newcommand{\blackcircle}[1]{%
    \tikz[baseline=(char.base)]{
        \node[shape=circle, fill=black, text=white, inner sep=1pt] (char) {#1};
    }%
}

\usepackage{graphicx}
\usepackage{subcaption}

\usepackage{amssymb}
\usepackage[hidelinks,bookmarksopen=false]{hyperref}
\usepackage{cleveref}

\begin{document}

\title{Inside Job: Stake Concentration and Validator-Associated Extraction on Solana}

\author{
\IEEEauthorblockN{
Yujing Chen\textsuperscript{1},
Zhiyuan Wan\textsuperscript{1,2,*},
Difan Xie\textsuperscript{1,2},
Xiaohu Yang\textsuperscript{1,2}
}
\IEEEauthorblockA{
\textsuperscript{1}The State Key Laboratory of Blockchain and Data Security,
Zhejiang University, Hangzhou, China
}
\IEEEauthorblockA{
\textsuperscript{2}Hangzhou High-Tech Zone (Binjiang) Institute of
Blockchain and Data Security, Hangzhou, China
}
\IEEEauthorblockA{
\{chenyujing, wanzhiyuan, yangxh\}@zju.edu.cn,
xiedifan@bcds.org.cn
}
\thanks{*Zhiyuan Wan is the corresponding author.}
}

\IEEEoverridecommandlockouts
\makeatletter\def\@IEEEpubidpullup{6.5\baselineskip}\makeatother
\IEEEpubid{\parbox{\columnwidth}{
		Network and Distributed System Security (NDSS) Symposium 2027\\
		22--26 March 2027, Seoul, Republic of Korea\\
		ISBN 978-1-970672-09-1\\  
		https://dx.doi.org/10.14722/ndss.2027.[23$|$24]xxxx\\
		www.ndss-symposium.org
}
\hspace{\columnsep}\makebox[\columnwidth]{}}

\maketitle

\begin{abstract}
\input{sections/abstract}
\end{abstract}

\IEEEpeerreviewmaketitle

\section{Introduction}
\input{sections/intro}

\section{Background}
\input{sections/background}

\section{Threat Model}
\label{sec:threat_model}
\input{sections/threat_model}

\section{Datasets}
\label{sec:dataset}
\input{sections/method_dataset.tex}

\section{Stake Concentration and Dynamics}
\label{sec:stake}
\subsection{Methodology}
\input{sections/method_RQ1}
\subsection{Results}
\input{sections/results_RQ1}

\section{Block Production and Sandwich Activity}
\label{sec:block}
This section examines whether validators that persistently deviate from typical block-production patterns also exhibit higher sandwich activity in and around their leader windows. We first identified anomalous block production based on slot duration and transaction-packing behavior, and then tested whether sandwich activity is disproportionately concentrated around the leader windows of the identified validators.
\subsection{Methodology}
\input{sections/method_RQ2}

\subsection{Results}
\input{sections/results_RQ2}

\section{Validator-Associated Extraction}
\label{sec:profit}
Section~\ref{sec:block} identifies validators whose leader windows exhibit significant associations with sandwich activity.
However, such statistical associations alone cannot distinguish the mechanisms underlying the observed attacker-validator associations.
The observed associations may arise from different mechanisms, including self-dealing, coordinated extraction, or passive inclusion, which may produce similar on-chain observations.
We therefore conduct a series of analyses to further characterize attacker-validator associations and quantify associated profit flows, providing additional evidence for attribution analysis.

\subsection{Methodology}
\input{sections/method_RQ3}
\subsection{Results}

\input{sections/results_RQ3}

\section{Discussion}
\input{sections/discussion}

\section{Related Work}
\input{sections/related_work}

\section{Conclusion}
\input{sections/conclusion}

\section*{Acknowledgement}
\input{sections/ack}

\section*{Ethics Considerations}
\input{sections/ethics}

\bibliographystyle{IEEEtran}
\bibliography{reference}

\appendices %
\crefalias{section}{appendix}
\input{sections/appendix}

\end{document}

%% file: sections/abstract.tex
Solana is a high-throughput blockchain platform in which validators play a central role in consensus, block production, and transaction processing. 
Through stake-weighted leader selection and leader-based transaction forwarding, validators possess both protocol influence and privileged visibility into pending transactions. 
However, how validator privilege is distributed, exercised, and associated with security risks remains underexplored.
To address this gap, we perform a large-scale empirical study of Solana validators from three complementary perspectives: stake-based validator power distribution, block-production behavior, and validator-associated extraction. 
We construct three large-scale datasets capturing validators, block production, and sandwich activity, spanning 21.5 million blocks, over 1 billion Jito bundles, and over 0.6 million sandwich attacks on Solana.
Our findings reveal multiple security concerns associated with validator privilege. 
We find that validator-level measurements can underestimate stake concentration by overlooking shared operator control. 
We further identify persistent block-production behaviors associated with economic benefits, and elevated sandwich activity in their own leader windows of certain validators. 
Moreover, we uncover evidence of validator-associated extraction beyond sandwich attack prevalence, including a case with traceable fund flows consistent with validator-associated self-dealing, as well as patterns consistent with coordinated extraction across multiple validators. 
Based on our findings, we provide insights into validator security risks and discuss implications for validator accountability and protocol design.

%% file: sections/intro.tex
Solana departs from conventional blockchain transaction dissemination architectures by eliminating a global public mempool~\cite{solana2018}. 
Instead, its Gulf Stream protocol forwards pending transactions directly to current and upcoming leaders~\cite{solanaGulfStream}, concentrating pre-inclusion transaction visibility among a limited set of protocol-designated block producers. 
While this architecture reduces broad public exposure of pending transactions, it introduces a less explored security implication: the entities that obtain privileged visibility are also those entrusted with exclusive authority over transaction inclusion and ordering. 
A scheduled leader can observe pending transactions before inclusion, construct blocks independently, and determine transaction ordering without a separate builder layer as in Ethereum's proposer-builder separation~\cite{solana2018,heimbach2023ethereum}. 
Consequently, value extraction enabled by this privileged position may be substantially harder to observe and attribute than in systems where transaction visibility and block construction are separated.

The concentration of protocol privilege among validators introduces a distinct security concern: validators are not merely passive infrastructure providers. 
Validators operate in an incentive-driven ecosystem, deriving revenue from staking rewards, transaction fees, and Jito tips~\cite{solanaValidators,jitoRewards}. 
Meanwhile, their authority over transaction processing creates avenues for extractable value capture, particularly through transaction-ordering strategies such as sandwich attacks, which recent measurements report at more than 500,000 instances and approximately \$7.7M in user losses over four months~\cite{gerzon2025quantifying}. 
Solana's transaction-ordering model relies on the assumption that leaders process transactions neutrally. 
If entities entrusted with ordering transactions can themselves participate in, or facilitate, extraction from the transactions they process, the resulting concern extends beyond individual losses to the integrity of the transaction-ordering trust model.

Despite their central role, Solana validators remain underexplored from a security perspective.
Existing studies on Solana have primarily focused on performance and scalability~\cite{li2021bitcoin,duffy2021can,pierro2022can}, program security~\cite{cui2022vrust,smolka2023fuzz}, and transaction reliability~\cite{zheng2025failed}, leaving how validator power is distributed and exercised, and how such power may affect network security, poorly understood.
Prior MEV studies on Ethereum have extensively characterized extractable value and the incentives faced by block producers~\cite{daian2020flash,qin2022quantifying}; however, Ethereum's specialized builder ecosystem differs substantially from Solana, where scheduled leaders directly construct blocks~\cite{solana2018,heimbach2023ethereum}.
On Solana, Gerzon et al.~\cite{gerzon2025quantifying} quantified the prevalence of sandwich attacks and characterized extraction activity at scale, but their study does not investigate which parties create or benefit from these opportunities.
Whether validators themselves participate in extraction, and how such involvement can be attributed using public on-chain evidence, remain open questions.
This paper bridges the gap between measuring extraction at scale and attributing validator-associated extraction from public on-chain evidence.

We present a systematic study of Solana validators'  privileged position in the transaction-processing pipeline.
This privilege arises from two unique aspects of the protocol: stake-based influence over leader selection and consensus, and leader-based visibility into pending transactions.
We investigate how validator privilege is distributed, exercised, and associated with security risks through three questions:
(i) How is stake-based validator power distributed and concentrated among operators?
(ii) How is block-production authority exercised, and what economic outcomes are associated with such behavior?
(iii) When validator privileges coincide with extraction opportunities, what evidence supports attributing validator involvement in such activity?

To answer these questions, we construct complementary datasets and develop analyses spanning stake-based validator power distribution, block-production behavior, and validator-associated extraction.
Our datasets cover 21.5 million blocks and 1.05 billion Jito bundles over 50 epochs, as well as 628,763 sandwich attacks across 41 epochs.
We first examine how stake-based validator power is distributed by reconstructing multi-validator operators from public metadata and stake-delegation relationships.
We then characterize how validator authority is exercised by identifying persistent block-production deviations relative to client-specific baselines and examining their association with economic outcomes.
Finally, we investigate validator-associated extraction by combining leader-schedule-based statistical analysis with fund-flow tracing to examine whether observed associations between validators and sandwich attackers are supported by on-chain evidence.

Our findings reveal that validator privilege in Solana gives rise to multiple, distinct security concerns. 
Stake concentration is substantially higher than validator-level measurements suggest: aggregating validators by operator reduces the Nakamoto coefficient from 19 to 9, providing an upper bound on the number of independent entities controlling one-third of the stake; the top 10\% of operators control 72.5\% of network stake. 
Meanwhile, validators exhibit heterogeneous block-production behaviors: we identify 33 validators with persistent slow-slot behavior and 12 with persistent late packing, with the slow-slot group collecting 8.9\% of all Jito tips from only 4.7\% of leader slots; all seven validators showing significantly elevated sandwich activity in their own leader windows belong to the slow-slot group. 
We further find evidence of validator-associated extraction: in one fully traced case, two attackers operated exclusively in a single validator's leader windows, and their profits and validator-associated funds converged on the same receiving accounts, consistent with self-dealing; three attackers repeatedly aligned with the preceding leader windows of the same five validators, consistent with coordinated extraction. 
Notably, the validators associated with extraction are largely distinct from the operators that control substantial stake through validator nodes, suggesting that security risks of Solana validators involve multiple mechanisms rather than being explained by stake concentration alone.
We made the following contributions:
\begin{itemize}
    \item We present the first systematic empirical study of security risks associated with Solana validators, examining how validator privilege is distributed, exercised, and associated with extraction activity.
    \item We provide an operator-level analysis of Solana stake decentralization, revealing that validator-level measurements can underestimate stake concentration by treating validators controlled by the same operator as independent entities.

    \item We design a client-aware approach to characterize validator block-production behavior and identify persistent deviations from client-specific baselines.

    \item We present an evidence-based approach for analyzing validator-associated extraction by combining leader-schedule analysis and on-chain fund-flow tracing, while separating observable evidence from unobservable intent and undisclosed relationships.

    \item We release datasets and code\footnote{\url{https://anonymous.4open.science/r/Solana-Validator-Study-NDSS27}} to facilitate reproducibility and future research.
\end{itemize}

%% file: sections/background.tex
\subsection{Solana Validators and Leader Scheduling}

Validators participate in consensus by voting on blocks and produce blocks when selected as leaders.
Each validator has an \textit{identity account} that identifies it in the leader schedule and a separate \textit{vote account} that records its voting state and authorizes consensus votes~\cite{solanaValidators}.
Solana organizes block production into roughly 400-ms \textit{slots} and two-day \textit{epochs} of 432,000 slots.
Each slot is assigned to a \textit{leader} according to an epoch-level, stake-weighted schedule, so validators with more active stake receive more leader slots.
Leader slots are typically assigned in groups of four consecutive slots, giving a validator about 1.6 seconds of continuous block-production time. We refer to each such sequence as a \textit{leader window}.

SOL holders can delegate stake to validators without transferring ownership.
Delegated stake contributes to voting weight and leader assignments, while validators retain a \textit{commission} on the inflationary rewards. 
Stake pools manage stake and distribute it across multiple validators according to their delegation strategies.
For example, \textit{Marinade} aggregates user stake and delegates it across validators~\cite{marinade_stake_auction_market}, while the \textit{Solana Foundation Delegation Program} delegates Foundation-owned SOL to eligible validators~\cite{solana_foundation_delegation_criteria}.
A single entity may operate multiple validators, meaning that validator-level measurements do not necessarily correspond to independent participants.

\subsection{Transaction Propagation and Block Production}

Solana does not maintain a public mempool for pending transactions.
Users submit signed transactions to RPC nodes, which forward them to current and upcoming leaders through Solana's \textit{Gulf Stream} mechanism~\cite{solanaGulfStream,solanaTransactionRetry}.
Since upcoming leaders are known from the leader schedule, transactions can be forwarded before their corresponding leader slots.
Each slot contains 64 \textit{Proof of History} (PoH) ticks that mark its progress~\cite{solana2018}. 
The leader advances PoH while processing transactions and incrementally packing them into the block.

Solana measures transaction resource consumption in \textit{compute units} (CUs).
Each transaction specifies a CU limit, while each block has a maximum CU capacity.
The transaction signer pays a base fee and may additionally pay a \textit{priority fee} to the slot leader to compete for block space.
Jito-enabled validators can also receive transaction bundles through the Jito Block Engine.
A \textit{bundle} contains transactions that execute atomically and in a specified order within the same slot.
The Block Engine auctions submitted bundles and forwards selected ones to the leader.
Bundles may include Jito tips, providing another source of block-production revenue.

Validators use different client implementations for transaction processing and block production.
\textit{Agave} and \textit{Firedancer} are independent base clients, while \textit{Frankendancer} combines components from both~\cite{anzaAgave,firedancer,frankendancer}.
Variants including \textit{Jito}, \textit{JitoBAM}, and \textit{Harmonic} provide different block-building mechanisms~\cite{jitoSolana,jitobam,harmonic}.
Different client implementations and block-building mechanisms may therefore result in heterogeneous block-production behaviors.

\subsection{DeFi Trading and Sandwich Attacks}

Many Solana decentralized exchanges (DEXes), such as Raydium~\cite{raydium} and Pump.fun~\cite{pumpfun}, use \textit{automated market makers} to execute token swaps against liquidity pools~\cite{uniswapAMM}.
Each swap changes the pool state, so transaction ordering can affect subsequent swap prices.
Traders can limit price deviations through a \textit{slippage tolerance}, enforced as a minimum output or maximum input amount.

A \textit{sandwich attack} exploits a victim's pending swap and its allowable slippage.
The attacker first places a \textit{front-run} transaction to change the pool state, causing the victim to execute at a worse price,
and then reverses its position with a \textit{back-run} transaction to profit from the resulting price difference.
Conventionally, a sandwich consists of one front-run and one back-run surrounding the victim within the same block, with both attacker transactions signed by the same account~\cite{qin2022quantifying,zhou2021high,torres2021frontrunner,gerzon2025quantifying}.
Reported Solana variants relax these constraints, including \textit{cross-block} sandwiches spanning multiple blocks, \textit{multi-front/backrun} sandwiches involving multiple attacker transactions, and \textit{different-signer} sandwiches using different accounts for the front- and back-run~\cite{sandwiched2026,sandwiched2025detector}.

%% file: sections/threat_model.tex
\noindent\textbf{Adversary.}
We consider a block-producing Solana validator and its operator as the
adversary. Unlike external searchers, who compete for extraction
opportunities from outside the block production process, the validator
occupies a protocol-designated position that provides privileged access to
transaction flow and influence over transaction inclusion and ordering.
Our threat model requires no consensus violation: these capabilities arise
from protocol-compliant execution of the validator role.

\noindent\textbf{Capabilities.}
Stake determines how frequently a validator is selected as leader, while the
public leader schedule reveals its assigned slots in advance.
Because Solana transactions are forwarded toward upcoming leaders rather than
entering a global public mempool, a validator may observe transactions before
inclusion and, during its assigned slots, influence their inclusion and
relative ordering.
As this forwarding begins before leader rotation, such visibility extends to
slots adjacent to the validator's own leader windows.

\noindent\textbf{Adversarial Behavior.}
A sandwich observed during a validator's leader window may reflect three
cases: \emph{self-dealing}, where the validator operator controls the sandwich
accounts; \emph{coordinated extraction}, where an external searcher has an
operational or economic relationship with the operator; or \emph{passive
inclusion}, where the validator merely includes an independent searcher's
transactions and receives ordinary fees or bundle tips. Only the first two
fall within our threat model. Because these cases produce similar on-chain
artifacts, temporal co-occurrence alone is insufficient for attribution;
stronger evidence must link the profit-receiving accounts to the validator
operator or demonstrate systematic coordination.

\noindent\textbf{Assumptions and Scope.}
We assume profit-seeking but protocol-compliant validators, and exclude
consensus-layer misbehavior such as equivocation and chain reorganization, as
well as smart-contract vulnerabilities. We focus on sandwich attacks because
they directly depend on pre-inclusion visibility and relative transaction
placement; arbitrage and liquidation are outside our scope. Our analysis can
establish account links, statistical associations, and patterns consistent
with coordination, but on-chain evidence alone cannot establish subjective
intent or undisclosed agreements. We therefore do not claim to prove collusion.

%% file: sections/method_dataset.tex
We collected and processed data from multiple sources to construct three complementary datasets: the \textit{validator} dataset, the \textit{block production} dataset, and the \textit{sandwich attack} dataset. Table~\ref{tab:datasets} summarizes the data sources, epoch ranges, and sizes of the three datasets. Given that the three datasets have different epoch ranges, we used different windows based on the data required for each analysis.
Specifically, analyses of stake concentration and block-production behavior use
the full 50-epoch window, whereas analyses involving sandwich activity use the
41 epochs for which sandwich data are available.

\begin{table*}[t]
\centering
\caption{Summary of the datasets.}
\label{tab:datasets}
\begin{tabular}{@{}
    p{0.14\textwidth}
    p{0.34\textwidth}
    p{0.16\textwidth}
    p{0.28\textwidth}
    @{}}
\toprule
\textbf{Dataset} &
\textbf{Source} &
\textbf{Epochs} &
\textbf{Size} \\
\midrule

Validator &
Helius RPC; CLI registry; Solscan; Firedancer &
949--998 &
807 validators; 627,686 stakers \\

Block Production &
Helius RPC; Jito Bundle API; BAM IBRL API &
949--998 &
21,538,882 blocks \\

Sandwich Attack &
sandwiched.me &
953--962, 968--998 &
1,139,324 raw detections; 628,763 retained \\

\bottomrule
\end{tabular}
\par\smallskip
{\raggedright
\footnotesize\emph{Note:} Epochs 949--998 span March 30 to July 8, 2026.
\par}
\end{table*}

\subsection{Validator}
For each epoch, we collected four categories of validator-level data.
(i) \textbf{\textit{On-chain attributes.}} We obtained validator identity addresses (\texttt{nodePubkey}), vote account addresses (\texttt{votePubkey}), stake amounts, commission rates, and delinquency status using the \texttt{getVoteAccounts} RPC method. We observed no vote-account address changes during the measurement period and therefore used vote-account addresses as stable validator identifiers. Because validator identity addresses may change, we reconstructed the identity-to-vote-account mapping separately for each epoch using the corresponding \texttt{getVoteAccounts} records.
(ii) \textbf{\textit{Network attributes.}} We obtained validator gossip IP addresses using the \texttt{getClusterNodes} RPC method and mapped them to countries and autonomous system numbers using the March 2026 snapshot of the MaxMind GeoIP2 database~\cite{maxmind2016geoip2}.
(iii) \textbf{\textit{Validator metadata and client software.}} We collected validator-declared metadata, including names, websites, and Keybase usernames, from the Solana CLI \texttt{validator-info get} registry. We obtained validator client information from the Firedancer Reports API~\cite{firedancer2026api}.
(iv) \textbf{\textit{Stake delegation relationships.}} We queried the Stake Program using \texttt{getProgramAccounts} to obtain staker authorities, delegation amounts, and the corresponding delegated vote accounts. To identify publicly known stake accounts, we matched delegation accounts against 15 known stake pools and used public labels from Solscan~\cite{solscan2026} to label known stake whales among the top 100 stake accounts ranked by delegated stake.
Unless otherwise specified, we excluded delinquent validators from validator-level analyses because they do not participate in normal block production.

\subsection{Block Production}

Our block-production dataset captures slot-level block production and transaction composition by integrating data from the Helius RPC service, Jito Bundle API, and BAM IBRL API.
For each slot, we queried the Helius RPC \texttt{getBlock} method to obtain the leader identity, per-transaction CU consumption, priority fees, and transaction types (vote or non-vote).
We supplemented these records with Jito bundle data, including bundled transactions and bundle tips, from the Jito Bundle API~\cite{jito2026bundleapi}, and with block build times and transaction distributions across the 64 PoH ticks within each slot from the BAM IBRL API~\cite{bam2026ibrl}.
In total, \texttt{getBlock} returned data for 21,567,219 slots (99.9\% of all queried slots), while the IBRL API covered 21,538,882 slots (99.7\%).
We additionally collected 1,053,338,797 bundles from the Jito Bundle API.

\subsection{Sandwich Attack}

Our sandwich-attack dataset is constructed from detections provided by
sandwiched.me~\cite{sandwiched2026}.
The detector identifies sandwiches from transaction ordering, where one or more
front-running swaps precede a victim swap and one or more back-running swaps in
the opposite direction follow it.
It covers standard same-block, same-signer sandwiches as well as
\textit{cross-block}, \textit{multi-front/backrun}, and
\textit{different-signer} variants, which capture evasive behaviors such as
cross-block execution, split swaps, and wallet changes before the
back-run~\cite{sandwiched2025detector,sandwiched2025mev}.
The raw detections cover epochs 953--962 and 968--998.
Epochs 963--967 are excluded from all sandwich-based analyses and persistence
denominators because of an interruption in our data-collection pipeline; no
missing values are imputed.

\subsubsection{Filtering}
We applied two filters to improve the reliability of the raw detections.
First, we addressed ambiguity in transactions containing multiple swaps by
retrieving each front-run and back-run transaction through
\texttt{getTransaction}.
We excluded a sandwich if the back-run sell amount differed from the front-run
buy amount by more than 10\%, or if the front-run and back-run traded in the
same direction.
Following the 10\% tolerance used in prior work~\cite{qin2022quantifying}, this
filter reduced the dataset from 1,139,324 to 765,890 sandwiches.
Second, when a valid victim slippage bound was available, we parsed the
corresponding DEX instruction and required at least one victim transaction to
consume more than 80\% of its allowed slippage.
Sandwiches without a valid slippage bound were retained because their slippage
utilization could not be evaluated.
The final dataset contains 628,763 sandwiches, representing 55.2\% of the raw
detections.

These filtering criteria are deliberately conservative and may exclude genuine
attacks involving partial exits or asymmetry caused by fees and price impact.
We therefore treat the retained dataset as a lower bound on the true sandwich
population.
Appendix~\ref{app:sandwich-filter} evaluates alternative thresholds and shows
that our main results are robust to these choices.

\subsubsection{Value and Cost}
For each retained sandwich, we estimate its gross extracted value and execution
cost in SOL.
If the front-run swaps $x_a$ of token A for $x_b$ of token B and the back-run
swaps $y_b$ of token B for $y_a$ of token A, the gross extracted value in
token A is
$y_a-\frac{y_b}{x_b}x_a$.
Token A is SOL in 94.6\% of retained sandwiches.
For the remaining cases, we convert extracted values into SOL using prices for
the 500 most frequently occurring tokens from the Moralis Price
API~\cite{moralis2026}, with July 15, 2026 as a common reference date.
This procedure yields SOL-denominated values for 96.0\% of retained sandwiches.
Accordingly, count-based analyses include all retained sandwiches, whereas
value-based analyses exclude the remaining 4.0\%.

We define sandwich cost as the transaction fees and Jito tips paid for the
front-run and back-run transactions.
Across the value-covered subset, gross extracted value totals 117,490.4 SOL,
while sandwich costs total 1,605.7 SOL, equivalent to 1.4\% of gross extracted
value.

%% file: sections/method_RQ1.tex
To measure stake concentration, we aggregated validators by operator and analyzed operator-level stake from two complementary perspectives. We used epoch 998, the final complete epoch in our observation window, to characterize the cross-sectional distribution of stake across operators. We then examined epochs 949--998 to assess changes in operator participation and stake distribution over time.

\subsubsection{Validator Operator Identification}
Given that a single operator can run multiple validator nodes~\cite{solanaValidatorHealth},
treating each validator as an independent participant may underestimate
stake concentration and overestimate decentralization. 
Thus, we first identified validator operators in two stages.

\noindent\blackcircle{1}\textbf{ Validator linkage construction.} We established pairwise links between validators that were likely
operated by the same operator using two complementary sources of evidence:
validator \textit{metadata} and \textit{stake-delegation} relationships.

\noindent\textit{Metadata} based: 
We first linked validator pairs with identical website URLs or Keybase
usernames.
For validator names, we removed 58 common generic words
(e.g., ``by'', ``the'', and ``Solana'') and linked two validators if their
remaining names shared at least one word.
We then removed links supported only by generic websites
(e.g., ``solana.com'') or uninformative shared words.
Details of the stop words are provided in
Appendix~\ref{app:operator-id}.

\noindent\textit{Stake-delegation} based: 
We used concentrated stake-delegation relationships as indirect evidence that
two validators may belong to the same operator.
Thus, we constructed a bipartite graph with stakers and validators as nodes,
excluding staker addresses identified as staking pools.
An edge connects a staker to a validator if the staker accounts for more than
1\% of the validator's total stake, thereby focusing on substantial delegation
relationships.
We extracted connected components and retained those satisfying both of the
following conditions:
(i) each staker allocated at least 70\% of its stake to validators within the
component, and
(ii) each validator received at least 70\% of its total stake from stakers
within the component, where the validator's total stake includes stake
delegated through identified staking pools. The sensitivity analysis of the graph
thresholds is provided in Appendix~\ref{app:operator-id}. We further validated the candidate pairs, and excluded transient or structurally misleading components that did
not provide sufficient evidence that their validators belonged to the same
operator.
For each retained component, we considered each pair of validators within the
component as a same-operator link.

\noindent\blackcircle{2}\textbf{ Operator identification.}
We then integrated these links across evidence sources and epochs to identify persistent validator operators.
Specifically, we combined the validator links identified from metadata and stake-delegation
relationships and merged linked validators into operator groups.
We then assigned persistent operator labels across epochs using validator
metadata or the public names of associated stakers.
When neither source provided an informative label, we assigned an anonymous
operator identifier.
Validators not linked to any other validator were treated as
single-validator operators.

\subsubsection{Operator-Level Stake Concentration Measurement}
Based on the identified operators, we measured stake concentration using the
Nakamoto coefficient, defined as the minimum number of operators that
collectively control at least one third of the total stake.
We adopted the one-third threshold because Solana's BFT consensus requires a
two-thirds stake supermajority; thus, a coalition controlling one third of the
stake can prevent the remaining operators from reaching the required
supermajority~\cite{solana_tower_bft,castro1999practical}.
We refer to this minimum set of operators as the \textit{super-minority}.

We further characterized the distribution of stake across operators and their
dependence on stake pools, and examined how operator participation and stake
concentration evolved across epochs.
We also quantified the contribution of stake-pool delegation to operators'
stake growth over time.

%% file: sections/results_RQ1.tex
\subsubsection{Stake Structure in Epoch 998}
\begin{figure}[tb]
    \centering
    \includegraphics[width=0.65\linewidth]{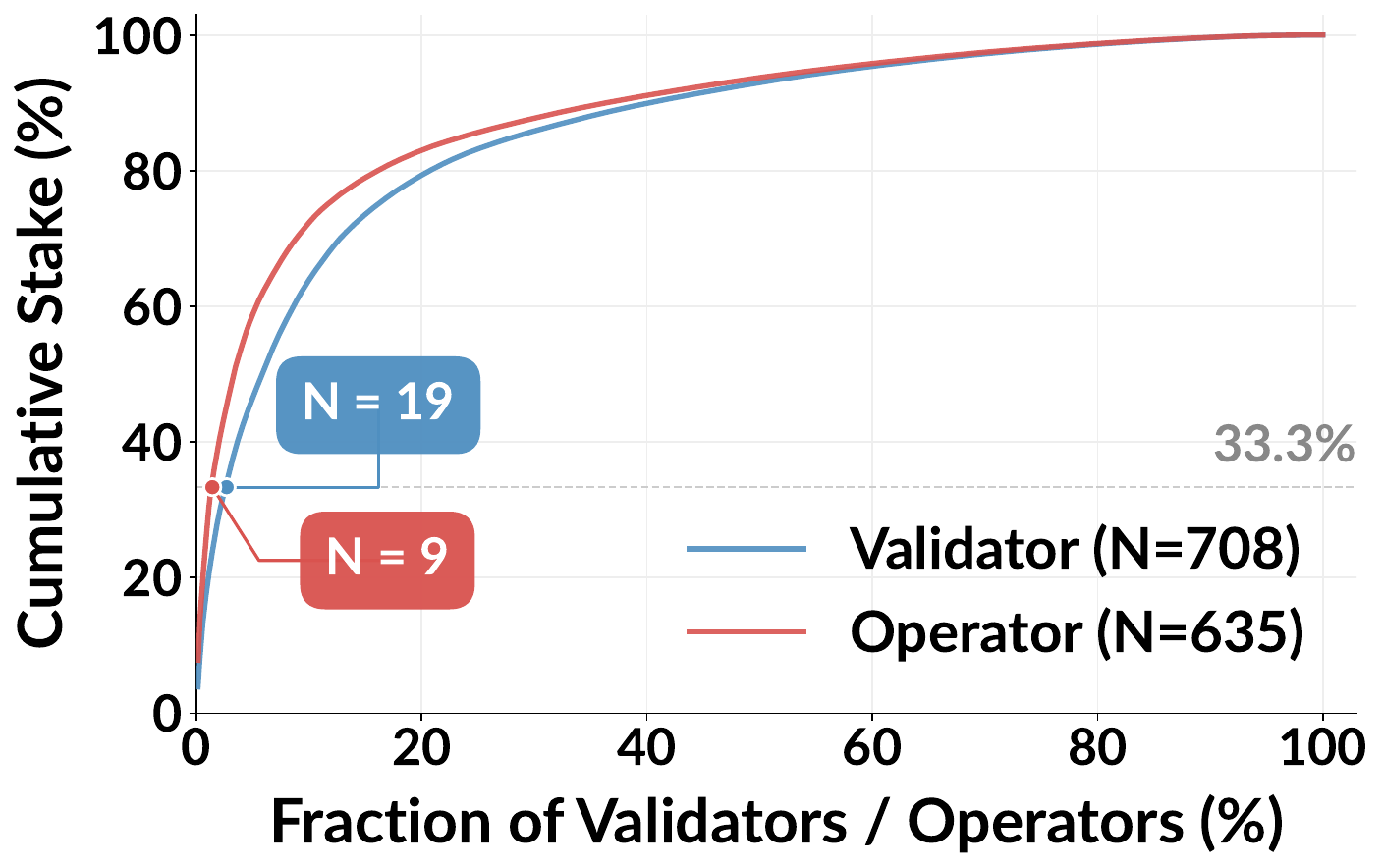}
    \caption{Cumulative stake distributions at the validator and operator levels in epoch 998. The horizontal line marks the one-third stake threshold; the annotations report the corresponding Nakamoto coefficients (19 validators and 9 operators).}
    \label{fig:rq1-stake-cdf}
\end{figure}

\noindent\textbf{Validator-Level vs. Operator-Level Stake.}
Validator-level measurements mask stake concentration when a single operator
runs multiple validator nodes. In epoch 998, we linked 117 validators to 38
multi-validator operators, which collectively controlled 175.8M SOL, or
40.9\% of the network stake. Multi-validator operation generally involved
relatively small fleets: 34 of the 38 operators ran fewer than five validators.
These validators nevertheless held substantial stake, with 24 of the 117
individually holding more than 1M SOL. Operator-level stake was highly skewed in epoch 998: the top 1\% and 10\% of operators controlled 27.3\% and 72.5\% of network stake, respectively, whereas the bottom 50\% collectively controlled only 6.2\% (Fig.~\ref{fig:rq1-stake-cdf}).
Under our operator mapping, aggregating
validators by operator reduced the Nakamoto coefficient from 19 to 9,
demonstrating that treating validators as independent participants can
substantially overestimate Solana's decentralization.

Validator-level measurements understate the stake controlled by operators
that are already represented in the super-minority. Six of the nine operators
in the operator-level super-minority ran multiple validators. Five of these six
had at least one validator in the validator-level super-minority, but also
controlled smaller validators whose stake was not attributed to the same
participant in the validator-level view. Coinbase, for example, controlled
33.6M SOL across 12 validators, with individual stakes ranging from 724K to
4.0M SOL. Figment controlled 26.0M SOL across three validators: two held more
than 5M SOL each, while the third held only 3,090 SOL. Except for one anonymous
operator, the operator-level super-minority consisted of well-known
organizations, including major exchanges and staking or infrastructure
providers.

\noindent\textbf{Operator Visibility in Public Metadata}. Public validator metadata provides incomplete coverage of operator affiliation.
Among the 38 multi-validator operators, eight had no operator-identifying
metadata on any of their validators, while another eight had such metadata for
only a subset of their validators. In epoch 998, these 16 operators collectively
controlled 105.2M SOL. This limitation persisted even for well-known operators:
among the 12 validators we associated with Coinbase, only six identified
``Coinbase'' in their validator names, while the remaining six contained no
metadata linking them to Coinbase. We also identified five otherwise anonymous
two-validator groups, each controlling approximately 5M SOL and splitting that
stake nearly evenly between its two validators. 

\begin{figure}[tb]
    \centering
    \includegraphics[width=0.55\linewidth]{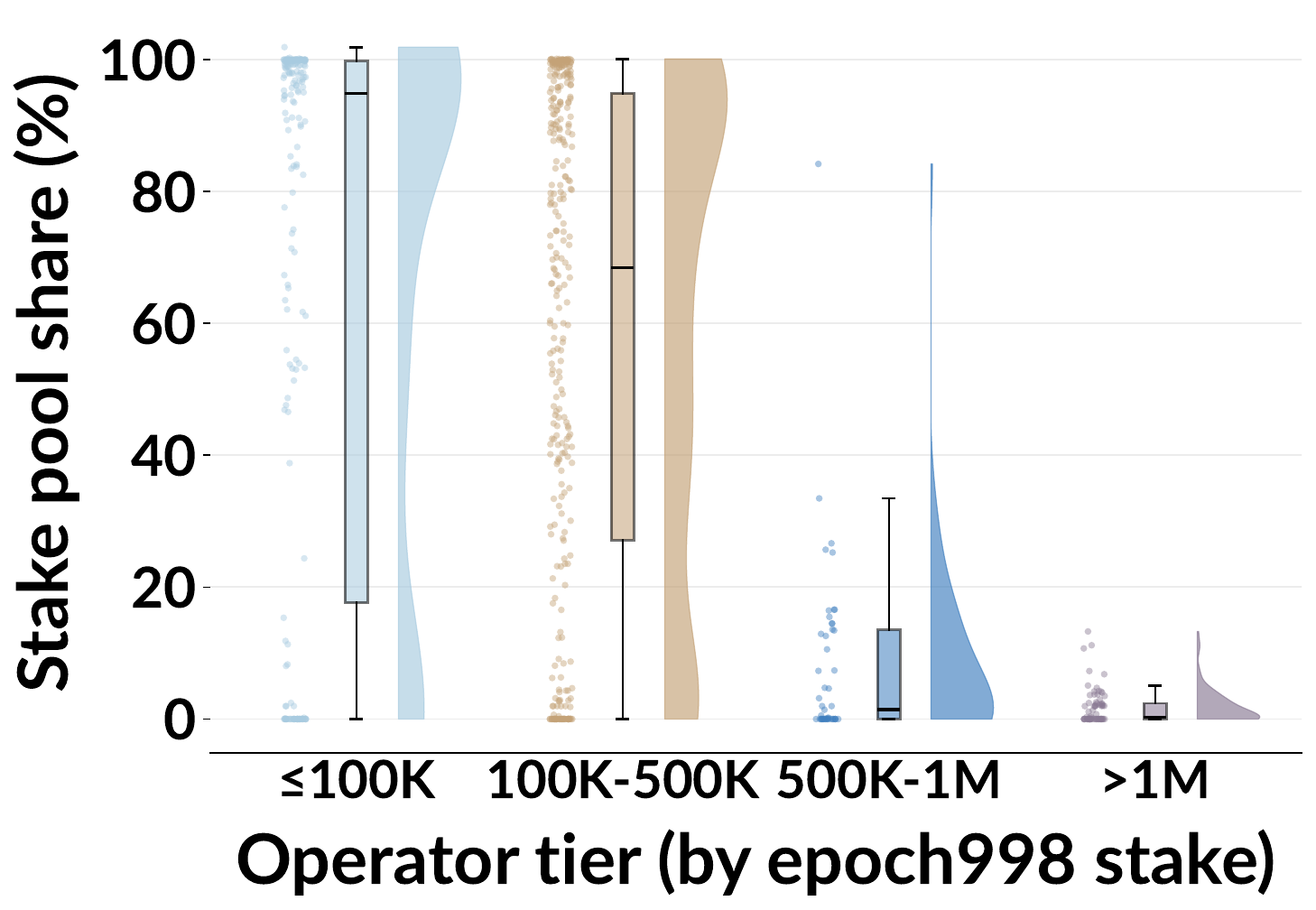}
    \caption{Delegated-stake shares across operator size tiers in epoch 998.}
    \label{fig:rq1-pool-share}
    \vspace{-10pt}
\end{figure}

\noindent\textbf{Delegation Dependence across Operator Sizes}.
Dependence on external delegation varied sharply with operator size. In epoch 998, the 15 delegation sources tracked in our dataset allocated 49.6M SOL, equivalent to 11.55\% of network stake. The Solana Foundation Delegation Program was the largest source, accounting for 4.7\% of network stake, followed by JitoSOL (2.3\%), DoubleZero (1.2\%), and Marinade (1.2\%). As shown in Fig.~\ref{fig:rq1-pool-share}, operators holding less than 100K SOL received a median of 94.9\% of their stake from these sources. The median delegated share remained 68.5\% among operators holding 100K--500K SOL, but declined sharply for larger operators. These results show that many small operators derived most of their stake from a limited set of pools and delegation programs. Thus, although the long tail comprises many distinct operators, the allocation of stake to these operators remains highly dependent on institutional delegation.

\subsubsection{Operator Turnover and Stake Dynamics}
The active operator population contracted while operator-level stake concentration increased modestly over the observation period. From epoch 949 to 998, the number of operators decreased from 699 to 635, even as total network stake increased by 1.2\%. Over the same period, the operator-level Nakamoto coefficient decreased from 10 to 9.

Operator exits were concentrated among smaller operators, whereas the largest operators remained active and increased their aggregate stake. 
Across the observation period, 87 operators exited and 23 entered, producing a net decline of 64 operators.
Exits were concentrated among smaller operators: 70 of the 87 exiting operators had held less than 100K SOL at their peak, and another 12 had held between 100K and 500K SOL, together accounting for 94.3\% of all exits.
By contrast, all seven operators holding more than 10M SOL in epoch 949 remained active through epoch 998 and collectively gained 6.7M SOL. Smaller stake cohorts generally lost aggregate stake, whereas the largest-operator cohort gained stake.

External delegation accounted for much of the stake growth among initially small operators. Of the 269 operators holding less than 100K SOL in epoch 949, 127 (47.2\%) had increased their stake by epoch 998, gaining 7.46M SOL in total. Solana Foundation Delegation accounted for 25.5\% of this increase, followed by Marinade (22.0\%) and JitoSOL (17.2\%); together, these three sources accounted for 64.7\%.

The three sources exhibited different allocation patterns. Solana Foundation Delegation allocated new stake to 107 operators, with a median allocation of 18,359 SOL, whereas Marinade allocated 74.6\% of its new delegations to its ten largest recipients. JitoSOL allocated stake only to validators running the Jito client. These patterns are consistent with their stated mechanisms: Marinade primarily ranks validators by potential yield, whereas the Solana Foundation and JitoSOL consider broader validator-performance and network-related criteria~\cite{marinade_stake_auction_market,solana_foundation_delegation_criteria,jito_delegation_criteria}. The results suggest that delegation-program design may influence how stake growth is distributed among small operators.

%% file: sections/method_RQ2.tex
Validator block production is shaped by both the Solana validator client implementation used by a leader and validator-level block-production behavior. 
We therefore developed a sequence of analyses to identify validators whose block-production behavior deviated from client-level baselines and to examine whether such deviations were associated with elevated sandwich activity. 
Specifically, we first characterized block production across clients, then identified validators exhibiting persistent deviations from these client-level patterns, and finally analyzed sandwich activity preceding these validators' leader windows.

\subsubsection{Block Production Characterization}

We first characterized block production across clients to establish client-level reference distributions for detecting validator-level deviations. 
Using our validator dataset and block production dataset, we mapped each produced block to the validator client used by its leader. 
We then characterized block production along three dimensions: (i) \textbf{\textit{Block-construction timing:}} we measured the block build time and the PoH tick at which 50\% of the total CU was reached, which capture the overall and intra-slot timing of block construction, respectively.
(ii) \textbf{\textit{Transaction packing and processing efficiency}}: we measured CU utilization to assess how fully blocks were filled. 
We also calculated aggregate transactions per second (TPS) for each client as the total number of transactions across its blocks divided by the total block build time.
(iii) \textit{\textbf{Block-production economics}}: we measured priority fees and Jito tips to characterize block-production revenue.
These measurements established client-level reference distributions for block-production behavior, which served as baselines for identifying validators whose behavior deviated from typical client-level patterns.

\subsubsection{Validator-Level Behavior Deviation Detection} 
Using the client-level reference distributions established above, we detected validators whose block-production behavior consistently deviated from the expected behavior of their corresponding clients. 
We focused on two types of deviations: \textbf{\textit{slow slots}} and \textbf{\textit{late packing}}~\cite{solana2018}. 
Slow slots capture delays in overall block production, where block build time exceeds the nominal slot duration of around 400 ms. 
Late packing captures intra-slot behavior, where validators delay transaction packing and broadcast the completed block only near the end of a slot rather than progressively propagating shreds during block construction as enabled by Solana's streaming block propagation design.

To quantify deviations from client-specific behavior, we defined both client-specific and absolute thresholds for each metric. 
For each client and metric, we defined the client-specific upper threshold as $Q3 + 1.5\times IQR$, where $Q3$ is the third quartile and $IQR$ is the interquartile range. 
For slow block production, we used non-handoff block build time as the metric because handoff slots are more strongly affected by network conditions and exhibit substantially higher variation in block build time. 
We additionally imposed an absolute threshold of 600 ms, corresponding to 1.5 times the nominal 400-ms slot duration, to capture substantial delays even when such delays were common among validators running the same client. 
For late packing, we used the PoH tick at which 50\% of total CU was reached and imposed an absolute upper bound of tick 60.

Given that some clients had limited adoption, their client-level distributions could be dominated by a small number of validators. 
For \textit{Firedancer Jito}, \textit{Firedancer Vanilla}, \textit{Frankendancer Vanilla}, and \textit{Firedancer Harmonic}, which were each used by at most 18 validators during our measurement period, we therefore derived thresholds from the corresponding global slot-level distributions instead. 
All other clients were used by at least 35 validators. 
In addition, because Harmonic and BAM clients exhibit distinct block-building characteristics~\cite{chorusone2025timing, helius2025bam, harmonic2025}, we constructed the reference distribution for Frankendancer/Firedancer Harmonic clients from all Harmonic-produced slots, while comparing other clients against slots produced by non-Harmonic and non-JitoBAM clients.

We performed detection separately for each epoch to identify persistent validator-level deviations. 
For each validator in each epoch, we calculated the median non-handoff block build time and the median PoH tick at which 50\% of CU was reached. 
We used epoch-level medians rather than individual slots to reduce the influence of transient network effects and isolated abnormal slots. 
A validator-epoch was marked as anomalous for slow block production when its median non-handoff block build time exceeded either the corresponding client-specific threshold or the absolute threshold of 600 ms, and as anomalous for late packing when its median 50\%-CU PoH tick exceeded either the corresponding client-specific threshold or the absolute upper bound of tick 60. 
We separately identified slow block production and late packing using these metric-specific criteria. 
We retained a validator in each category only if it exhibited the corresponding anomalous behavior in more than 5 epochs and in more than one third of its active epochs. 

\subsubsection{Sandwich Activity Measurement}
\label{sec:rq2-sandwich}

To examine whether validators exhibiting anomalous block-production behavior were associated with elevated sandwich activity, we measured sandwich activity around their leader windows.
A leader window consists of consecutive slots led by the same validator.
For each validator, we analyzed sandwich activity within two types of leader windows:
(i) the validator's own leader windows, where it directly produces blocks, and
(ii) the \textit{preceding leader windows}, which immediately precede the validator's own leader windows and may provide the validator with visibility into pending transactions as an upcoming leader through the Gulf Stream protocol~\cite{solana2024}.

We formulated a null hypothesis under which sandwich attacks were distributed across leader windows according only to validators' leader schedules, without additional concentration associated with specific validators.
For each epoch $t$, let $N_t$ denote the total number of sandwich attacks, and let $O_{v,t}^{own}$ and $O_{v,t}^{pre}$ denote the observed numbers of sandwich attacks occurring in validator $v$'s own and preceding leader windows, respectively.
Let $p_v^{own}(t)$ and $p_v^{pre}(t)$ denote the expected probabilities of a sandwich attack falling into these two sets of leader windows.
Under the null hypothesis, for $x\in\{own,pre\}$, we model:
\[
O_{v,t}^{x}\sim \mathrm{Binomial}(N_t,p_v^{x}(t)).
\]
$p_v^{own}(t)$ is the fraction of leader windows led by $v$ in epoch $t$, while $p_v^{pre}(t)$ is the fraction of leader windows immediately preceding $v$'s leader windows.
We combined the epoch-level null distributions across epochs for each validator and computed one-sided $p$-values to identify validators whose observed sandwich activity significantly exceeded the schedule-based expectation.
We applied the Benjamini-Hochberg correction~\cite{benjamini1995controlling} to account for multiple testing and considered validators with adjusted $p<0.05$ to exhibit significant concentration of sandwich activity.
We additionally required the overall observed-to-expected ratio across epochs to be at least 1.5 as a minimum effect-size criterion.

The binomial model assumes that sandwich occurrences are independent trials.
To evaluate whether our findings depended on this assumption, we additionally performed a cluster-preserving permutation test as a robustness check.
Within each epoch, we preserved the observed sandwich-attack sequence, including its temporal clustering, while randomly shifting its alignment with the leader schedule.
This procedure evaluates sandwich concentration under randomized schedule alignment without requiring individual sandwich occurrences to be independent, while retaining the binomial model as our primary specification.

We further evaluated whether detected associations persisted across epochs.
Given that individual epochs often contain too few sandwich attacks for reliable testing, we computed the ratio between the observed and expected numbers of sandwich attacks for each validator in each epoch.
A ratio above one indicates more sandwich attacks than expected under the null model.
We considered a validator to exhibit persistent sandwich activity if this ratio exceeded 1.5 in at least one third of its active epochs.
See additional details and sensitivity analyses for the enrichment and persistence thresholds in Appendix~\ref{app:persistence}.

%% file: sections/results_RQ2.tex
\begin{table*}[t]
    \centering
    \scriptsize
    \caption{Block-production characteristics across validator clients. Values are medians over analyzed blocks except Aggregate TPS (total transactions / total block build time).}
    \label{tab:rq2-client-stats}
    \begin{tabular}{lrrrrrrrrr}
\toprule
Client &
\makecell{\# Validators\\(Epoch 998)} &
\makecell{Slot Share\\(\%)} &
\makecell{Handoff\\(ms)} &
\makecell{Non-handoff\\(ms)} &
\makecell{PoH Tick at\\50\% CU} &
\makecell{CU Utilization\\(\%)} &
\makecell{Priority Fees\\($10^{-3}$ SOL)} &
\makecell{Jito Tips\\($10^{-3}$ SOL)} &
\makecell{Aggregate\\TPS} \\
\midrule
        Agave JitoBAM       & 322   & 29.7  & \cellcolor{gray!5}429  & \cellcolor{gray!0}358  & \cellcolor{gray!15}32 & \cellcolor{gray!10}44.3 & \cellcolor{gray!5}9.03  & \cellcolor{gray!30}1.37 & \cellcolor{gray!50}1294.8 \\
        Agave Jito          & 207   & 27.9  & \cellcolor{gray!0}418  & \cellcolor{gray!5}361  & \cellcolor{gray!5}31  & \cellcolor{gray!10}44.5 & \cellcolor{gray!5}8.80  & \cellcolor{gray!15}0.80 & \cellcolor{gray!35}1256.0 \\
        Agave Harmonic      & 59    & 18.1  & \cellcolor{gray!20}450 & \cellcolor{gray!50}403 & \cellcolor{gray!35}35 & \cellcolor{gray!20}46.0 & \cellcolor{gray!45}12.87  & \cellcolor{gray!35}1.56 & \cellcolor{gray!30}1243.9 \\
        Frankendancer Jito  & 38    & 8.7   & \cellcolor{gray!10}435 & \cellcolor{gray!5}364  & \cellcolor{gray!65}40 & \cellcolor{gray!25}46.7 & \cellcolor{gray!10}9.25  & \cellcolor{gray!35}1.56 & \cellcolor{gray!65}1325.3 \\
        Agave Rakurai       & 32    & 7.9   & \cellcolor{gray!35}469 & \cellcolor{gray!45}400 & \cellcolor{gray!35}35 & \cellcolor{gray!40}50.3 & \cellcolor{gray!15}9.92  & \cellcolor{gray!65}2.93 & \cellcolor{gray!65}1323.1 \\
        Agave Vanilla       & 23    & 2.4   & \cellcolor{gray!65}518 & \cellcolor{gray!5}363  & \cellcolor{gray!0}30  & \cellcolor{gray!0}42.5  & \cellcolor{gray!0}8.39   & \cellcolor{gray!0}0.04 &  \cellcolor{gray!0}1174.3 \\
        Frankendancer Harmonic & 17  & 2.2   & \cellcolor{gray!65}519 & \cellcolor{gray!65}419 & \cellcolor{gray!35}35 & \cellcolor{gray!65}54.7 & \cellcolor{gray!65}15.05  & \cellcolor{gray!30}1.47 & \cellcolor{gray!45}1280.0 \\
        \bottomrule
    \end{tabular}
    \vspace{-15pt}
\end{table*}

\subsubsection{Client-Level Block Production Characteristics}
Table~\ref{tab:rq2-client-stats} compares block-production characteristics and revenue across validator clients.
Although validators in our measurement period adopted a diverse set of clients, stake and block production were concentrated among a small number of widely deployed variants.
Specifically, Agave JitoBAM, Agave Jito, and Agave Harmonic together accounted for 75.0\% of the total stake and produced 75.7\% of the slots, making their block-production characteristics dominant in the observed network.

Client implementations exhibited substantial differences in block-construction timing and transaction-packing behavior.
Frankendancer Jito reached 50\% of its total CU at the latest median PoH tick (40), compared with 31--32 for Agave Jito and Agave JitoBAM.
Agave Harmonic and Agave Rakurai also exhibited relatively late-packing behavior, reaching 50\% CU at median tick 35, while showing longer median non-handoff build times of 403 ms and 400 ms, respectively.
Frankendancer Harmonic exhibited the longest non-handoff build time (419 ms) with a median 50\%-CU tick of 35.

The differences in block-production behavior coincided with different revenue profiles.
Agave Rakurai achieved the highest median Jito tips (0.0029 SOL per block), which were 3.7$\times$ and 2.1$\times$ those of Agave Jito and Agave JitoBAM, respectively.
Agave Harmonic and Frankendancer Jito followed with median Jito tips of 0.0016 SOL per block.
A similar trend was observed for priority fees: Frankendancer Harmonic achieved the highest median priority fees (0.015 SOL per block), followed by Agave Harmonic, Agave Rakurai, and Frankendancer Jito with 0.013, 0.0099, and 0.0093 SOL per block, respectively.

Higher CU utilization and revenue, however, do not necessarily translate into higher transaction processing throughput.
Frankendancer Harmonic achieved the highest CU utilization (0.547) and priority fees (0.015 SOL per block), but also incurred the longest non-handoff build time (419 ms) and achieved only 1,280.0 TPS, lower than Frankendancer Jito (1,325.3 TPS).
A similar trade-off was observed for Agave Harmonic, which achieved higher CU utilization (0.460) and priority fees (0.0129 SOL per block) than Agave JitoBAM and Agave Jito, but exhibited longer non-handoff build time (403 ms) and the second-lowest throughput among major clients (1,243.9 TPS).
The results reveal a trade-off between maximizing block utilization and maintaining rapid block construction.

\begin{figure}[tb]
    \centering
    \begin{subfigure}[t]{0.48\linewidth}
        \centering
        \includegraphics[width=0.87\linewidth]{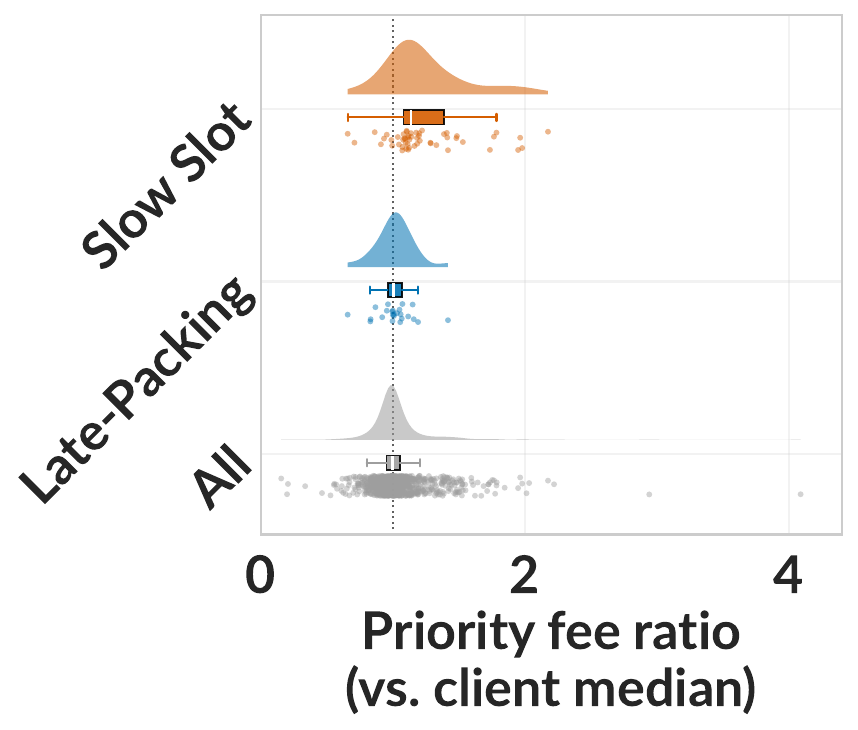}
        \caption{Priority fee}
        \label{fig:rq2-fee-ratio}
    \end{subfigure}
    \hfill
    \begin{subfigure}[t]{0.48\linewidth}
        \centering
        \includegraphics[width=0.65\linewidth]{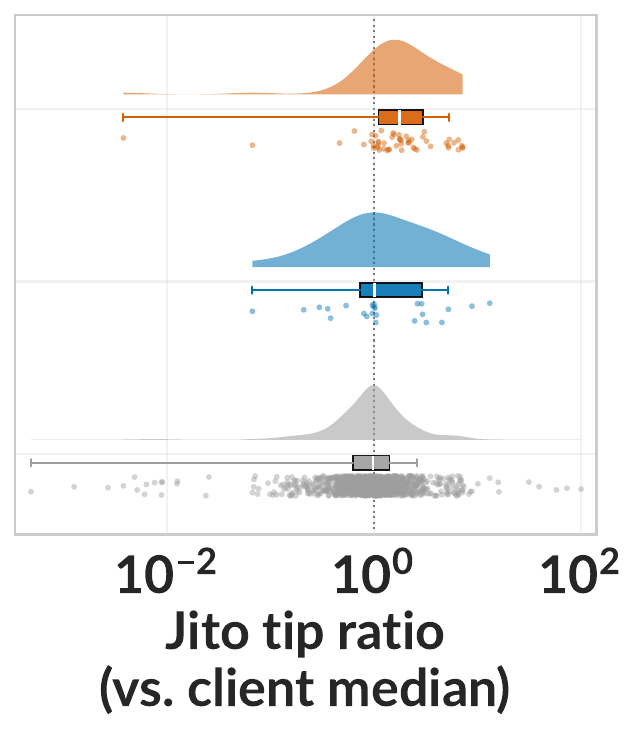}
        \caption{Jito tips}
        \label{fig:rq3-tip-ratio}
    \end{subfigure}

     \caption{Validator revenue ratios relative to the corresponding client medians for Slow-Slot, Late-Packing, and all validators. The ratios are computed separately for priority fees and Jito tips. Validators switching clients contribute one observation for each client they used.}
    \label{fig:rq2-temporal}
    \vspace{-4pt}
\end{figure}

\subsubsection{Slow-Slot Validators}
We detected 33 validators operated by 26 operators that exhibited persistent slow-slot behavior during our measurement period.
These validators collectively controlled 20.85M SOL (4.9\% of total stake) and produced 1.02M leader slots (4.7\% of all slots).
Most detected validators exhibited moderate but recurring deviations from their client-specific block-production baselines.
Specifically, 25 validators had median non-handoff build times between 350 and 450 ms, exceeding their corresponding client-specific thresholds by only a few to several tens of milliseconds.
Two validators exhibited median build times between 450 and 550 ms, while six validators showed substantially larger deviations, with medians ranging from 600 to 892 ms and exceeding their corresponding thresholds by approximately 150--450 ms.
Despite accounting for only 4.7\% of leader slots, these validators accounted for 5.3\% of all priority fees and 8.9\% of all Jito tips during the measurement period.
Their share of Jito tips was therefore nearly twice their share of leader slots.
Moreover, Fig.~\ref{fig:rq2-fee-ratio} shows that revenue elevation was widespread among detected validators relative to their corresponding client medians.

The observed slow-slot behavior of validators was not fully explained by validator location or network latency alone.
Among the 33 detected validators, 23 exhibited anomalous epochs while operating in Amsterdam, Frankfurt, or London, which are widely used validator-hosting locations with relatively low-latency connectivity~\cite{helius2024solana}.
At the same time, anomalous behavior also appeared in several non-hub locations.
Nine validators outside these major hubs exhibited anomalous build times together with elevated Jito tips, reaching 2.03--7.48$\times$ their corresponding client medians.
Conversely, only a small number of validators exhibited anomalous delays without clearly elevated revenue, for which network effects remain a possible explanation.

Slow-slot behavior was not limited to small operators or isolated validators.
For example, one multi-validator operator ran three validators that collectively controlled 5.29M SOL (1.2\% of stake), and all three exhibited anomalous block-production delays.
Similarly, among six validators operated by a single large operator (15.38M SOL, 3.6\% of stake), four smaller validators running Agave JitoBAM exhibited persistent slow-slot behavior, while other validators operated by the same entity and using the same client did not.
These validators experienced build-time increases from approximately 360 ms to 400--411 ms around Epoch 960, accompanied by elevated Jito tips for most of them.
The contrast among validators sharing similar operator, client, or geographic characteristics indicates that the observed deviations cannot be fully attributed to client choice or deployment location.

\subsubsection{Late-Packing Validators}

We identified 12 validators exhibiting persistent late-packing behavior.
Unlike slow-slot validators, late-packing validators did not exhibit a consistent revenue elevation pattern.
Their transaction packing was substantially delayed within the slot: 9 of the 12 validators reached 50\% CU at median PoH ticks between 60 and 64.
As shown in Fig.~\ref{fig:rq3-tip-ratio}, priority fees generally remained close to their corresponding client medians, while Jito tips varied substantially across validators, ranging from below 0.5$\times$ to above 5$\times$ the client median.

Late-packing behavior was concentrated among Firedancer-based clients.
9 of the 12 late-packing validators used Firedancer-based clients, with median packing positions around 61 ticks.
During our measurement period, 8 of 14 Firedancer Jito validators, 6 of 10 Firedancer Vanilla validators, and the only observed Firedancer Harmonic validator exhibited persistent late-packing behavior.
The observations indicate that late-packing behavior was primarily associated with specific client implementations rather than a general revenue-enhancing strategy.

\subsubsection{Validators with Elevated Sandwich Activity}
Elevated sandwich activity was not concentrated among high-stake validators.
Among the 19 validators exhibiting persistently elevated sandwich activity, 17 held less than 600K SOL, while the remaining two held 791K and 1.43M SOL, respectively.
Three of these validators had exited the network by Epoch 998, leaving 16 active validators at that point.
The stake distribution indicates that concentrated sandwich activity was not simply a consequence of controlling a large fraction of the leader schedule.

\begin{figure}[tb]
    \centering
    \begin{subfigure}[t]{0.45\linewidth}
        \centering
        \includegraphics[width=0.72\linewidth]{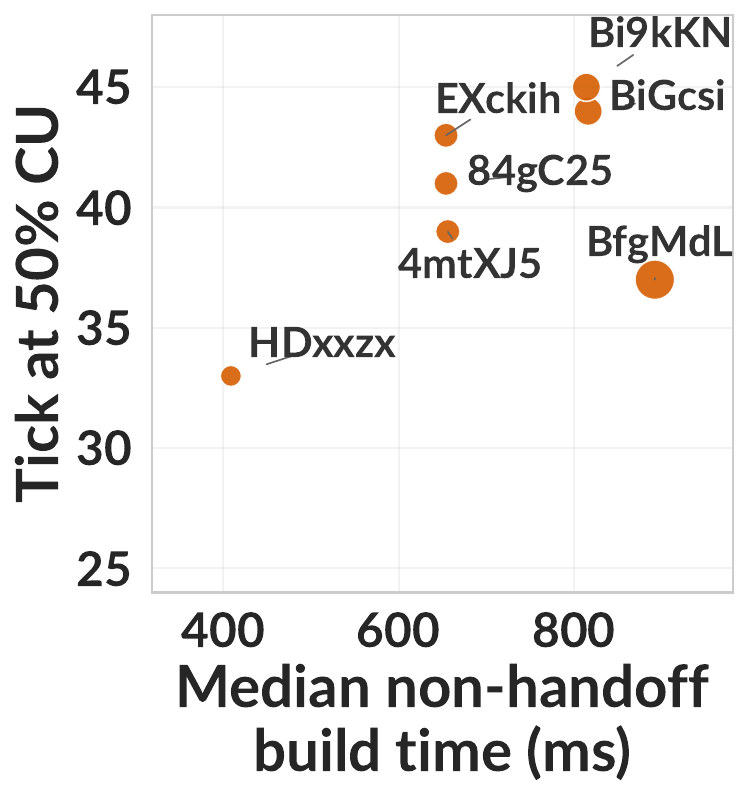}
        \caption{Own leader windows}
        \label{fig:rq2-sandwich-local}
    \end{subfigure}
    \hfill
    \begin{subfigure}[t]{0.45\linewidth}
        \centering
        \includegraphics[width=0.72\linewidth]{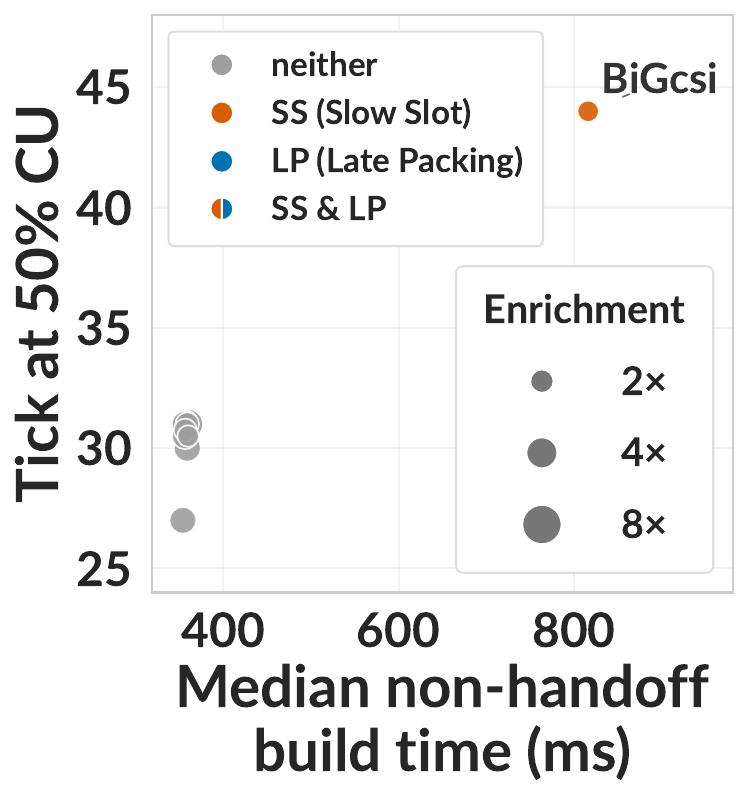}
        \caption{Preceding leader windows}
        \label{fig:rq2-sandwich-pre}
    \end{subfigure}
    \caption{Block-production characteristics of validators with persistently elevated sandwich activity in their own (left) and preceding (right) leader windows. The figure compares median non-handoff build time and the PoH tick at which 50\% of CU is reached, with bubble size indicating sandwich enrichment (observed-to-expected sandwich ratio).}
    \label{fig:rq2-sandwich}
    \vspace{-6pt}
\end{figure}

Delayed block production frequently co-occurred with elevated sandwich activity among these validators. 
Fig.~\ref{fig:rq2-sandwich-local} shows the block-production characteristics of validators with persistently elevated sandwich activity in their own leader windows.
All seven validators with significant sandwich concentration in their own leader windows also exhibited slow-slot behavior, with median non-handoff build times ranging from approximately 409 to 892 ms.
Six of the seven validators operated in Amsterdam, Frankfurt, or London, but other validators in the same locations did not exhibit similarly elevated sandwich activity.
These observations suggest that delayed block production and sandwich concentration were associated, while deployment location alone was insufficient to explain the observed pattern.

Elevated sandwich activity often coincided with higher revenue relative to client baselines, but was also observed without revenue elevation.
All seven validators earned at least 1.2$\times$ their client median in priority fees, and five received more than 1.6$\times$ their client median in Jito tips.
This pattern is consistent with the possibility that these validators processed transactions generating higher fees or tips.
\texttt{BfgMdL} provides a contrasting example: it had the highest median build time (892 ms) and the strongest sandwich concentration, with 2,219 observed attacks compared with 276.7 expected under the null model.
Despite using Agave Jito and exhibiting highly concentrated sandwich activity, it received almost no Jito tips, showing that elevated sandwich activity did not necessarily coincide with corresponding tip enrichment.

\subsubsection{Block-Production Deviations and Sandwich Activity}
All seven validators with persistently elevated sandwich activity in their own leader windows exhibited slow-slot behavior, indicating that delayed block production and sandwich concentration frequently co-occurred in these validators.
In contrast, sandwich concentration in preceding leader windows did not coincide with anomalous block production, except for validators that also exhibited elevated sandwich activity in their own leader windows.
Overall, the observations suggest that the relationship between block-production deviations and sandwich activity is primarily observed during validators' own leader windows rather than preceding windows alone.

%% file: sections/method_RQ3.tex
We first constructed attacker entities by clustering the accounts executing sandwich attacks, accounting for signing-account rotation. We then examined whether these attackers exhibited persistent associations with validators' leader windows beyond expectations based on validator leader schedules. Finally, we quantified sandwich profits, identified validator-related accounts, and traced fund flows to characterize potential economic relationships between attackers and validators.

\subsubsection{Attacker Entity Construction}
For each sandwich, we grouped the signers of its front-run and back-run transactions into the same attacker entity, since different-signer sandwiches can use different accounts for the front-run and back-run transactions.
Across sandwiches, we further merged attacker entities that shared at least one signer account and treated each connected component as a single attacker entity.
This grouping allows an attacker entity to span multiple signer accounts linked through different-signer sandwiches or shared signers across sandwiches.
In total, we identified 36,549 attacker entities associated with 40,721 signer accounts.

\subsubsection{Attacker-Validator Association Analysis}
We used statistical tests to determine whether an attacker exhibited an association with a validator beyond expectations under the null hypothesis.
Following the threat model and the leader-window analysis in Section~\ref{sec:rq2-sandwich}, we considered both a validator's own leader windows and preceding windows where pending transactions may potentially be observed before execution.
For each attacker-validator pair, we derived the expected probability of observing sandwiches in these windows from the validator's leader schedule in the corresponding epoch.
Let $n_{a,t}$ be the number of sandwiches initiated by attacker $a$ in epoch $t$, and let $O_{a,v,t}^{own}$ and $O_{a,v,t}^{pre}$ denote the observed number of sandwiches occurring in $v$'s own and preceding leader windows, respectively.
Let $p_v^{own}(t)$ and $p_v^{pre}(t)$ denote the expected probabilities that a sandwich falls into these two types of windows in epoch $t$.
Under the null hypothesis, for $x\in\{own,pre\}$, we model:
\[
O_{a,v,t}^{x}\sim \mathrm{Binomial}(n_{a,t},p_v^{x}(t)).
\]
$p_v^{own}(t)$ is the fraction of leader windows led by $v$ in epoch $t$, while $p_v^{pre}(t)$ is the fraction of leader windows immediately preceding $v$'s leader windows.
We computed one-sided $p$-values testing whether the observed counts exceeded the expected counts under the null model and applied the Benjamini-Hochberg false discovery rate correction~\cite{benjamini1995controlling} for multiple testing.
We then applied the same 1.5$\times$ enrichment and persistence criterion as Section~\ref{sec:rq2-sandwich}, adapted to attacker-validator pairs, across epochs (see Appendix~\ref{app:persistence} for an analysis of threshold sensitivity).
As a result, we found 13 attacker-validator pairs, involving 9 attackers and 8 validators, that exhibited persistent concentration of sandwich attacks in the validator's own leader windows.
We also found 16 attacker-validator pairs in preceding leader windows, involving 4 attackers and 6 validators.

\subsubsection{Fund Flow Tracing}
We traced fund flows for attacker-validator pairs identified by the association analysis.

\noindent\blackcircle{1}\textbf{ Sandwich Profit Measurement}. For a sandwich, we first measured gross profit in the input token of the front-running swap. 
Specifically, if the front-run spends $x_a$ units of the input token to receive $x_b$ units of the intermediate token, and the back-run spends $y_b$ units of the intermediate token to receive $y_a$ units of the input token, the gross profit is calculated as $y_a-(y_b/x_b)x_a$. 
We converted non-SOL profits to SOL using the price-conversion procedure described for the sandwich dataset and defined net profit as gross profit minus the transaction fees and Jito tips paid by the front-run and back-run transactions. 

\noindent\blackcircle{2}\textbf{ Relevant Account Identification}. For each attacker, we considered all accounts associated with the attacker.
For each associated validator, we considered its identity account, vote account, vote authority account, withdraw authority account, and dominant non-pool staker.
We manually reviewed validator information and transaction histories to identify withdraw authorities and account for authority changes.
We used the \texttt{getTransactionsForAddress} RPC method to collect transactions signed by these accounts.
We then parsed transaction instructions to identify swap, transfer, and staking events.

\noindent\blackcircle{3}\textbf{ Fund-Flow Graph Construction}. Based on identified events, we constructed a fund-flow graph, where nodes represented accounts and edges represented fund movements.
Each edge recorded the transferred amount, transfer time, and slot in which the transfer occurred.
We recursively expanded the fund-flow graph by tracing accounts receiving or sending major fund flows from each node.
The expansion terminated when funds reached one of the following endpoints:
(i) an address with no observable outgoing fund movements;
(ii) an exchange account labeled on Solscan, where further tracing became infeasible; or
(iii) an address with extensive interactions with diverse counterparties, making further attribution infeasible.

\noindent\blackcircle{4}\textbf{ Traceable Profit Flow Analysis}.
We used the fund-flow graph to examine whether profits retained by sandwich attackers could be linked to validator-related accounts through direct transfers or traceable intermediate accounts.
We considered a profit flow to be traceable when the transferred value reached validator-related accounts without passing through centralized exchanges, where fund mixing prevents transaction-level provenance.
We quantified the amount of attacker profit associated with each validator by aggregating traceable transfers identified in the fund-flow graph.

\noindent\blackcircle{5}\textbf{ Exchange-Mediated Evidence Analysis}. %
We analyzed exchange-mediated flows separately as temporal-consistency evidence.
A match occurs when an exchange-to-validator transfer follows an attacker-to-exchange transfer within four hours; we used 24 hours as a sensitivity window.
These matches measure temporal overlap rather than traced provenance and therefore are not included in the self-extraction share.

%% file: sections/results_RQ3.tex
\subsubsection{Persistent Attacker-Validator Associations}
Table~\ref{tab:attacker-validator-summary} summarizes attacker-validator pairs exhibiting statistically significant associations with validators' own or preceding leader windows.
Overall, we observed 10 attackers associated with 14 validators, covering 8.6\% of detected sandwiches and accounting for 9.7\% of gross profit.
The associations exhibit two distinct patterns. 
Two attackers (\texttt{KKKzQm} and \texttt{HwGqFn}) showed validator-specific concentration, with all their detected sandwiches occurring within a single validator's own leader windows.
In contrast, three attackers (\texttt{7nCRbe}, \texttt{7CtW3v}, and \texttt{HqXf7B}) exhibited associations with multiple validators, primarily through preceding leader windows, accounting for around one quarter of their sandwich activity and profit.

\begin{table}[tb]
\centering
\caption{Summary of attackers exhibiting persistent associations with validators.}
\label{tab:attacker-validator-summary}
\resizebox{\linewidth}{!}{
\begin{tabular}{l c r@{~$\mid$~}l r@{~$\mid$~}l}
\toprule
\multirow{2}{*}{Attacker}
& \# Validators
& \multicolumn{2}{c}{Associated Sandwich}
& \multicolumn{2}{c}{Associated Gross Profit}
\\
& (Own / Preceding)
& \# & \%
& SOL & \%
\\
\midrule
\texttt{KKKzQm}
& 1 / 0
& 1,224 & 100.0\%
& 4.7 & 100.0\%
\\

\texttt{HwGqFn}
& 1 / 0
& 292 & 100.0\%
& 20.4 & 100.0\%
\\

\texttt{7nCRbe}
& 3 / 5
& 1,715 & 28.5\%
& 620.6 & {24.9\%}
\\

\texttt{7CtW3v}
& 2 / 5
& 1,766 & 28.2\%
& 537.5 & {21.5\%}
\\

\texttt{HqXf7B}
& 1 / 5
& 1,714 & 27.5\%
& 518.6 & {20.7\%}
\\

\texttt{6LL3fq}
& 0 / 1
& 83 & 9.6\%
& 28.9 & {6.5\%}
\\

\texttt{fGyU4Q}
& 1 / 0
& 328 & 7.6\%
& 15.7 & {7.7\%}
\\

\texttt{Hd5wMo}
& 1 / 0
& 117 & 5.5\%
& 12.4 & {5.3\%}
\\

\texttt{C2f5Gu}
& 2 / 0
& 248 & 1.8\%
& 30.0 & {2.0\%}
\\

\texttt{E45YLW}
& 1 / 0
& 220 & 1.7\%
& 28.3 & {1.8\%}
\\
\bottomrule
\end{tabular}
}
\end{table}

\emph{Robustness Analysis}. To examine whether these associations could be explained by factors unrelated to validator behavior, we investigated the role of geographic proximity.
Lower network latency between attackers and validators may facilitate faster transaction propagation and inclusion, potentially leading to spurious associations.
Among the 14 associated validators, 12 were located in Amsterdam, Frankfurt, or London, which are popular locations for validator deployment.
These cities also hosted many validators that were not associated with attackers.
In epoch 998, Amsterdam, Frankfurt, and London hosted 82, 117, and 25 validators, respectively, among which only 3 (3.7\%), 7 (6.0\%), and 2 (8.0\%) exhibited significant attacker associations.
The remaining two associations occurred in Toronto and Moscow, each of which hosted only one validator.
These results suggest that geographic proximity alone cannot explain why specific validators exhibit statistically significant associations with sandwich attackers.

\subsubsection{Evidence Consistent with Validator-Associated Extraction}
\begin{figure}[t]
    \centering
    \includegraphics[width=0.8\linewidth]{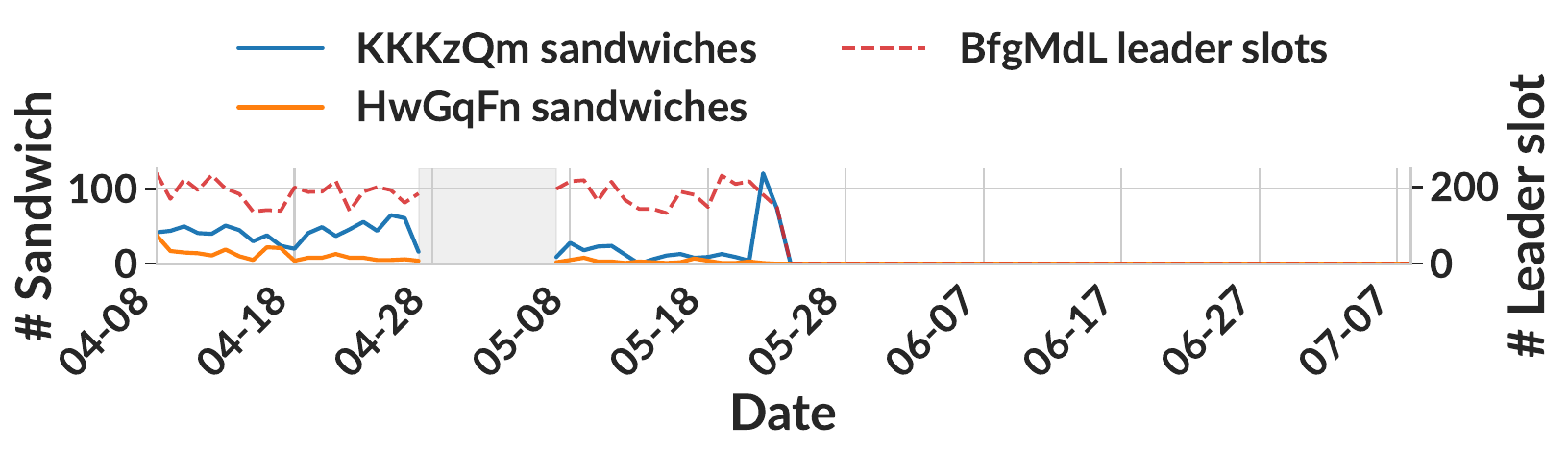}
\caption{Temporal alignment between sandwich activities of attackers \texttt{KKKzQm} and \texttt{HwGqFn} and the leader slots of validator \texttt{BfgMdL}.}
    \label{fig:rq3-temporal-bfgmd}
\vspace{-15pt}
\end{figure}

The attackers \texttt{KKKzQm} and \texttt{HwGqFn} exhibited an association concentrated on validator \texttt{BfgMdL}.
Specifically, all detected sandwiches initiated by the two attackers during our measurement period occurred within \texttt{BfgMdL}'s own leader windows.
As shown in Fig.~\ref{fig:rq3-temporal-bfgmd}, the attackers' activity ceased after \texttt{BfgMdL} disappeared from the network, indicating a strong temporal alignment between attacker activity and the validator's operational lifetime.
In addition, the observed temporal pattern coincided with a substantial change in \texttt{BfgMdL}'s stake status.
The validator operated with approximately 380K SOL in delegated stake, all delegated by the anonymous staker \texttt{49Fpxu}.
The staker withdrew the entire stake at epoch 975, after which \texttt{BfgMdL} became delinquent from epoch 977 and disappeared from the network by epoch 982.

The two attackers exhibited consistent profit-forwarding behavior across detected sandwich attacks.
Specifically, all observed sandwiches by the two attackers were executed through dedicated programs, and their backrun transactions frequently included additional transfer instructions that forwarded sandwich-derived value to external accounts rather than Jito tip accounts.
During the measurement period, the two attackers extracted a net profit of 25.02 SOL and transferred 23.66 SOL (94.6\%) through these profit-forwarding transfers. 

We further traced the receiving accounts of the two attackers' historical profit transfers beyond the measurement period.
Among sandwich-related transfers, 58 receiving accounts received at least 96.5\% of their incoming transfers from transactions included in slots produced by a single validator identity.
The receiving accounts corresponded to 58 historical validator identity addresses, which mapped to 47 validators after accounting for identity address changes.
Across the traced historical transfers, the two attackers transferred 8,229.1 SOL to validator-associated receiving accounts.
The observed alignment between attacker profit transfers and validator-related accounts is consistent with \textit{validator-associated extraction}.

\begin{figure}[tb]
    \centering
    \includegraphics[width=0.8\linewidth]{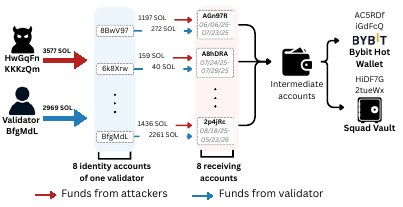}
    \caption{Converging fund-flow paths between sandwich attackers (\texttt{KKKzQm} and \texttt{HwGqFn}) and accounts related to validator \texttt{BfgMdL}.}
    \label{fig:kkk_fund_flow}
\vspace{-15pt}
\end{figure}

Among the validators associated with attacker profit transfers, validator \texttt{BfgMdL} exhibits the strongest evidence consistent with \textit{self-dealing} behavior.
As shown in Figure~\ref{fig:kkk_fund_flow}, attacker profits and \texttt{BfgMdL}-related funds converged on the same set of receiving accounts.
The attackers transferred 3,577.1 SOL to these receiving accounts, while eight historical \texttt{BfgMdL} identity addresses transferred an additional 2,969 SOL to the same accounts.
For the \texttt{BfgMdL} identity address adopted in August 2025 and used thereafter, the corresponding account \texttt{2p4jRc} received 2,261 SOL through 5,965 transfers.
During the measurement period, the transfers received by the accounts corresponded to approximately 80\% of \texttt{BfgMdL}'s total transaction fee revenue.
The absence of significant incoming transfers beyond their initial funding is consistent with the receiving accounts serving as aggregation addresses for validator rewards.

\subsubsection{Evidence Consistent with Cross-Validator Coordination in Sandwich Extraction}
\begin{figure}[tb]
    \centering
    \includegraphics[width=0.8\linewidth]{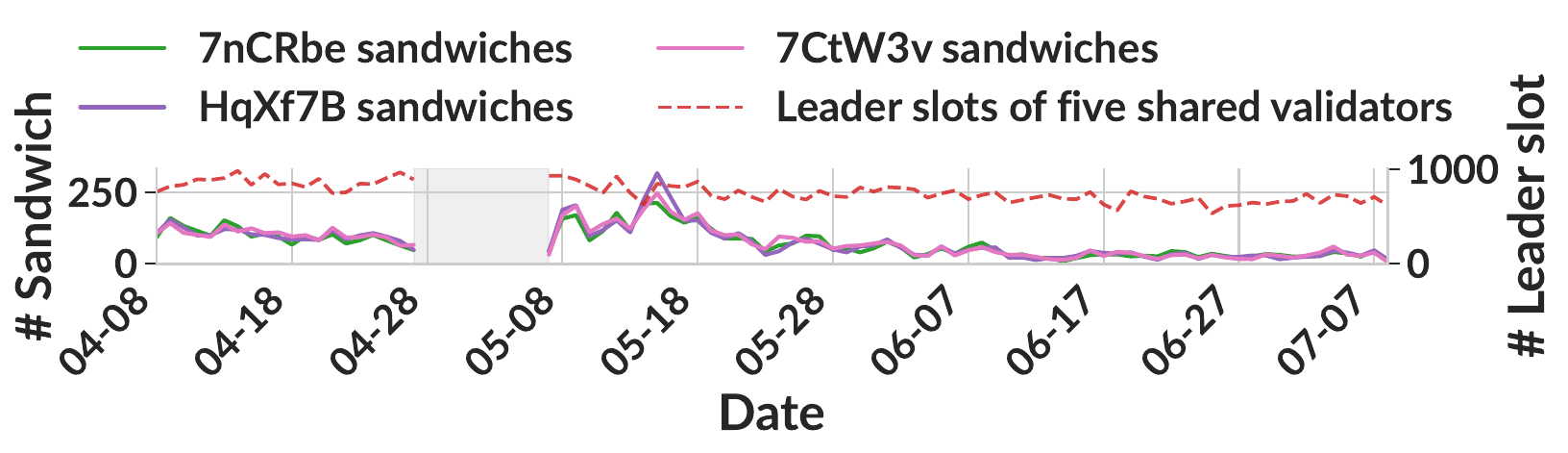}
    \caption{Temporal alignment between sandwich activities of attackers \texttt{7nCRbe}/\texttt{7CtW3v}/\texttt{HqXf7B} and preceding leader windows of shared validators.}
    \label{fig:rq3-temporal-7ncrbe}
\vspace{-10pt}
\end{figure}

The attackers \texttt{7nCRbe}, \texttt{7CtW3v}, and \texttt{HqXf7B} exhibited significant preceding-window associations with multiple validators, sharing the same five validators (\texttt{E5UXkz}, \texttt{6vG7fg}, \texttt{8cqck8}, \texttt{8a4juh}, and \texttt{HLXxkm}).
Sandwiches associated with the five validators accounted for 28\% of the three attackers' total sandwich activity.
As shown in Figure~\ref{fig:rq3-temporal-7ncrbe}, the three attackers exhibited highly similar temporal trends, with their sandwich activities aligning with the preceding leader windows of the shared validators. The temporal alignment suggests that the attackers may have exploited similar visibility opportunities associated with these validators.

\begin{figure}[tb]
    \centering
    \includegraphics[width=0.88\linewidth]{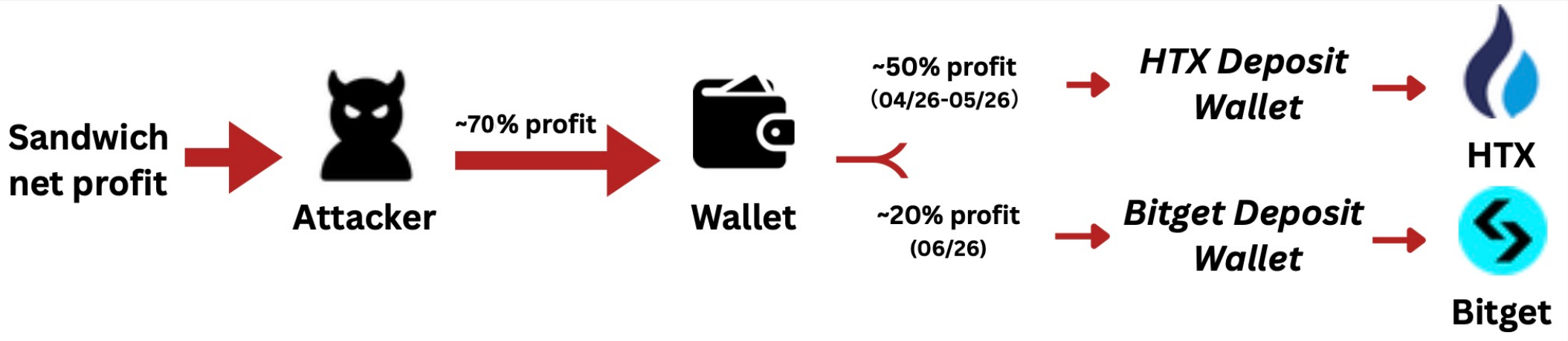}
   \caption{Profit-routing flows of attackers \texttt{7nCRbe}, \texttt{7CtW3v} and \texttt{HqXf7B}.}
    \label{fig:7ncrbe_fund_flow}
\vspace{-10pt}
\end{figure}

As shown in Figure~\ref{fig:7ncrbe_fund_flow}, the three attackers exhibited similar sandwich activity and profit-routing behaviors.
Specifically, they routed their sandwich profits through intermediate accounts, and subsequently transferred the funds to centralized exchanges, including HTX and Bitget.
During the measurement period, each attacker transferred approximately 1,280 SOL (around 50\% of net profit) to HTX and approximately 500 SOL (20\%) to Bitget.
Moreover, the similarity in profit-routing behaviors extended beyond their choice of exchange destinations.
In particular, transfers from their intermediate accounts to exchanges exhibited strong temporal alignment: 74 of 99 transfers (74.7\%) occurred within 30 minutes of transfers from other attackers, including 25 instances where multiple attackers transferred funds within closely aligned time windows.

We further examined whether the shared validator associations were accompanied by exchange-mediated value flows.
We observed temporal alignment between attacker-to-exchange transfers and subsequent exchange-to-validator transfers.
The corresponding attacker-to-exchange transfers involved four centralized exchanges (Bybit, HTX, BingX, and Gate.io).
Specifically, four of the validators (\texttt{E5UXkz}, \texttt{6vG7fg}, \texttt{8cqck8}, and \texttt{8a4juh}) were associated with 12--21 exchange-to-validator transfers totaling 368--1,038 SOL. Among these transfers, 8--10 (40\%--66.7\%) totaling 279.5--457.0 SOL (35.9\%--75.9\%) occurred within four hours after the corresponding attacker-to-exchange transfers.
Extending the matching window to 24 hours increased the matched transfers to 11--14 (50\%--60\%) and the matched amounts to 328.5--726.0 SOL (47.9\%--84.0\%), respectively.
In contrast, validator \texttt{HLXxkm} was associated with 17 exchange-to-validator transfers totaling 58 SOL, with at most two matched transfers even under the 24-hour window.

%% file: sections/discussion.tex
\subsection{Stake Concentration and Validator Economics}
Stake concentration on Solana may create a feedback loop in which consensus power and economic opportunities reinforce each other.
Higher stake increases the probability of leader assignments and associated revenue opportunities, including transaction fees, Jito tips, and inflationary rewards.
Meanwhile, validators incur substantial recurring costs regardless of their stake.
Community estimates highlight the economic pressure faced by smaller operators~\cite{solanaNodeCost,solanaNodeSetup}: annual voting and hardware costs are estimated at 300--350 SOL and 9.8K--11.8K~USD, respectively, with over 200K SOL in delegated stake typically required for meaningful net income.
Nevertheless, our operator-level analysis shows that around 80\% of operators controlled less than 500K SOL in Epoch 998 (Section \ref{sec:stake}).
Large operators often benefit from established brands, existing infrastructure, and staking relationships that further reinforce their ability to attract stake.
This imbalance may make it difficult for smaller operators to sustain economically competitive operations.

\subsection{Validator Incentives and Security Implications}
Validators face economic pressure to maximize revenue from their block-production opportunities, particularly when limited stake reduces leader opportunities and associated rewards.
Our analysis in Section~\ref{sec:profit} reveals that some validators associated with sandwich attackers exhibited common operational characteristics, including 0\% commission and substantial stake delegation from Marinade.
Such delegation increases leader opportunities and transaction visibility, potentially expanding opportunities for transaction-ordering strategies.

We also observed validators whose slow-slot behavior coincided with higher block revenue and concentrated own-window sandwich activity (Section~\ref{sec:block}), suggesting potential tensions between individual revenue-related incentives and network-wide performance and security.
The observed behaviors may be shaped by the economic incentives associated with stake delegation. Therefore, stake pools may provide a practical governance lever by incorporating persistent block-production and security-related behaviors into delegation decisions, rather than optimizing for delegator returns alone.

\subsection{Validator-Associated Sandwich Extraction}

Our results in Section~\ref{sec:profit} reveal two forms of validator-associated sandwich activity: (i) direct self-dealing within a validator's own leader windows, and (ii) indirect extraction enabled by privileged transaction visibility before upcoming leader slots.
The former is exemplified by the \texttt{BfgMdL} case, which provides the evidence consistent with self-dealing: sandwich activity was concentrated within the validator's block-production lifetime and accompanied by traceable value flows to accounts linked to the validator.
The latter was observed during Epochs 949--998, where three attackers were repeatedly associated with the same five validators prior to the validators' leader slots.
Such behavior may leverage Solana's Gulf Stream mechanism, which provides upcoming leaders with transaction visibility before their assigned slots without requiring sandwich transactions to appear in blocks produced by these validators.
Prior studies have shown that privileged order flow creates substantial MEV advantages~\cite{gupta2023centralizing,wang2025private,capponi2024proposer}. 
Solana's leader scheduling and Gulf Stream mechanism provide upcoming leaders with transaction visibility before their assigned slots, potentially creating a protocol-level source of validator-associated MEV.
Future work should therefore investigate whether pre-inclusion transaction visibility can enable validator-associated MEV strategies that are not directly observable from validator-produced blocks.

\subsection{Implications for Solana Design}

Existing responses to sandwich extraction, such as public disclosure and exclusion of validators associated with sandwich extraction, can address explicit cases but are less effective when robust validator--attacker relationships are difficult to establish.
Timing-based behaviors further complicate mitigation because strategic delay may be difficult to distinguish from legitimate block-building optimization.
At the protocol level, designs such as proposer-builder separation (PBS), as well as Solana's Harmonic~\cite{harmonic2025} and Constellation~\cite{solanaMCP} explore ways to reduce a single leader's discretion over transaction inclusion and ordering.
Nevertheless, our findings suggest that effective sandwich mitigation should address not only transaction-ordering authority but also the information asymmetry introduced by pre-inclusion transaction visibility.

%% file: sections/related_work.tex
Previous studies on Solana have primarily examined its performance, scalability, program security, and transaction reliability~\cite{li2021bitcoin,duffy2021can,pierro2022can,cui2022vrust,smolka2023fuzz,zheng2025failed}.
These studies characterize Solana's high-throughput architecture and identify vulnerabilities in its program exe cution environment, but do not examine the security implications of validator-level transaction processing and block production.
Recent studies have also investigated automated trading activities on Solana, 
including the implementation and on-chain behavioral patterns of trading bots~\cite{zheng2026demystifying}.
In particular, research on Solana's MEV ecosystem remains limited.
Gerzon et al.~\cite{gerzon2025quantifying} measured sandwich attacks in the Jito ecosystem,
and Liu et al.~\cite{liu2026into} characterized sandwich attacks on Solana and identified their associations with validators,
while \textit{Sandwiched.me}~\cite{sandwiched2026} provides an industry effort to detect and report sandwich activity.
However, existing work does not examine how validator stake concentration, block-production behavior, and transaction visibility relate to validator-associated extraction activity, nor does it systematically investigate the economic relationships between validators and sandwich attackers.

Beyond the security risks associated with smart contract code reuse~\cite{he2020characterizing,kondo2020code,wang2025clone}
and transaction interactions~\cite{zhang2020txspector,chen2025my},
transaction visibility and ordering authority introduce another source of security risks in blockchain systems through MEV.
Daian et al.~\cite{daian2020flash} introduced the concept of MEV, and subsequent studies developed methods to identify and quantify frontrunning, sandwich attacks, and other forms of MEV on Ethereum~\cite{zhou2021high,torres2021frontrunner,qin2022quantifying,weintraub2022flash,ferreira2024rolling}.
Later work examined how private transaction flows and rollups affect these opportunities~\cite{weintraub2022flash,ferreira2024rolling,gogol2026servesandwichmevattacks}.
However, these studies primarily focus on measuring MEV activities and their impact, rather than systematically analyzing how the parties with privileged transaction access and ordering authority may be involved in extraction activities.

Ethereum's PBS has reshaped block construction by introducing specialized builders and relays as independent participants in the block-building ecosystem.
Previous studies have examined concentration among builders and relays~\cite{heimbach2023ethereum} and investigated factors contributing to such concentration, including block-building advantages~\cite{bahrani2024centralization,yang2025decentralization} and private order flow~\cite{gupta2023centralizing,wang2025private,capponi2024proposer}.
Other work has shown that block producers may strategically adjust block-production behavior to increase MEV revenue~\cite{oz2023time}.
However, these findings primarily reflect Ethereum's separated block-building architecture, where proposing and building roles are distributed across different participants.
In contrast, Solana's scheduled validators directly construct blocks during their leader windows, combining transaction processing authority and block-production responsibility within a single protocol role.
Our work complements existing block-building studies by examining the security implications of validator-centric architecture.

%% file: sections/conclusion.tex
This work presents a systematic study of Solana validators, examining stake concentration, block-production behavior, and validator-associated extraction on Solana.
We observe that validator-level measurements can underestimate stake concentration by overlooking shared operator control.
We further identify persistent block-production behavior deviations associated with economic benefits.
Moreover, beyond measuring sandwich activity itself, we uncover evidence of validator-associated extraction.
Future work could investigate how transaction visibility and evolving block-building mechanisms shape validator-associated extraction, and how delegation and protocol designs can mitigate these risks without compromising network performance on blockchain systems.

%% file: sections/ack.tex
This research was supported by the National Natural Science Foundation of China (No. 62472383), the Fundamental Research Funds for the Central Universities (No. 226-2025-00004), and the Open Research Fund of the State Key Laboratory of Blockchain and Data Security, Zhejiang University.

%% file: sections/ethics.tex
Our study relies on publicly available blockchain and validator data and involves no active intervention in the Solana network.
Because our analyses infer validator operators and examine potentially sensitive behavioral patterns, we take care to avoid attribution beyond the available evidence.
We associate real-world operator identities only when supported by public information, and only in the context of stake-distribution measurements; validators and operators discussed in the context of anomalous or extraction-related behavior are referred to by pseudonymous identifiers, as are inferred groups lacking public identifying information.
For anomalous block-production behavior and attacker-validator associations, we distinguish observable on-chain evidence from inferences about intent or undisclosed relationships and limit our claims accordingly.

%% file: sections/appendix.tex
\section{Sandwich Dataset Filtering}
\label{app:sandwich-filter}
\input{sections/appendix_sandwich_filter}

\section{Operator Identification}
\label{app:operator-id}
\input{sections/appendix_operator_id}

\section{Anomalous Block Production Persistence}
\label{app:block-persistence}
\input{sections/appendix_anom_block_persistence.tex}

\section{Sandwich Activity Persistence Analysis}
\label{app:persistence}
\input{sections/appendix_persistence}

\section{Geographic Distribution}
\label{app:geo-infra}
\input{sections/appendix_geo_infra}

\section{Address Mapping}
\label{app:address-mapping}
\input{sections/appendix_address_mapping}

%% file: sections/appendix_sandwich_filter.tex
This section describes the slippage-utilization criterion used to filter our sandwich dataset and evaluates the sensitivity of the selected threshold.
We provide the definition of slippage utilization and examine how different thresholds affect dataset coverage.

\subsection{Slippage Utilization}
A swap transaction specifies a slippage bound that limits the amount the user is willing to receive or spend.
For an exact-input swap, the bound specifies the minimum output amount, whereas for an exact-output swap, it specifies the maximum input amount.
Let $A$ denote the actual amount exchanged on the constrained side of the swap and $L$ the corresponding slippage bound.
We define slippage utilization as
\begin{equation}
U_{\mathrm{slippage}} =
\begin{cases}
\frac{L}{A}, & \text{for an output bound},\\[2mm]
\frac{A}{L}, & \text{for an input bound}.
\end{cases}
\end{equation}
Thus, $U_{\mathrm{slippage}}$ approaches one when the actual execution approaches the user's slippage limit.
A high value therefore indicates that the sandwich consumed a large fraction of the victim's tolerated execution range.

\subsection{Threshold Sensitivity}
\label{app:sandwich-filter-threshold}
Among the 765,890 sandwiches remaining after the first filter, 733,206 (95.7\%) contained at least one victim transaction with an explicitly specified slippage bound, while 23,615 (3.1\%) contained no slippage protection and 9,069 (1.2\%) could not be analyzed because the corresponding DEX instructions could not be parsed.
We discarded the unparseable sandwiches, retained the 23,615 sandwiches without slippage protection, and further filtered the 733,206 sandwiches with slippage data.

\begin{figure}[ht]
    \centering
    \includegraphics[width=0.8\linewidth]{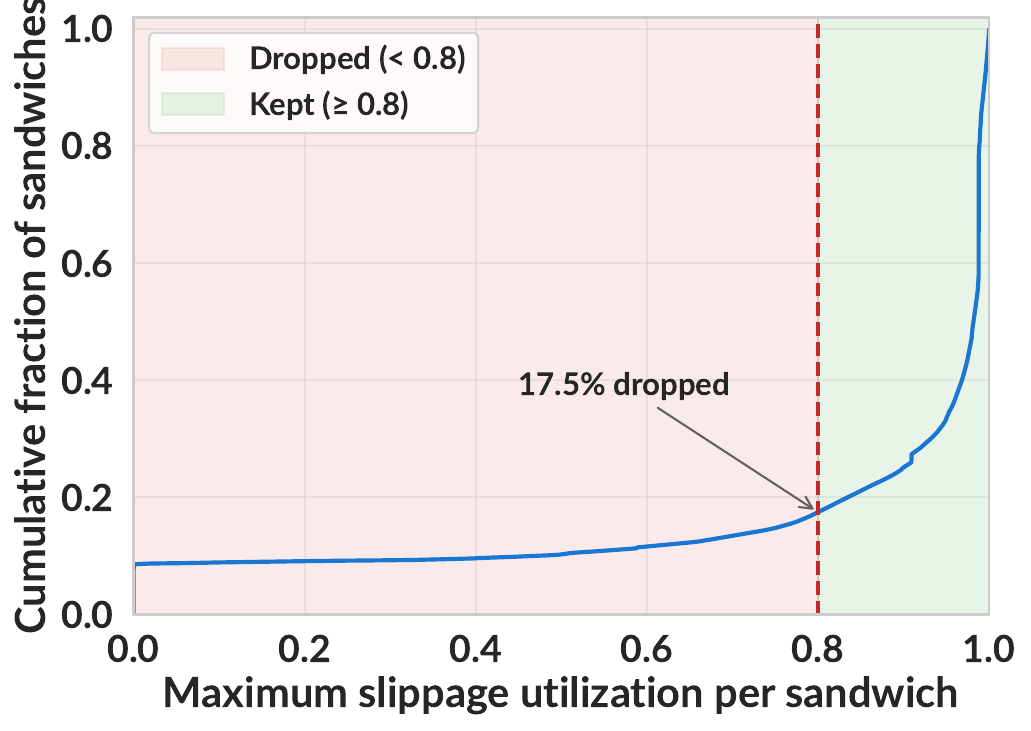}
    \caption{Distribution of the maximum victim slippage utilization across sandwiches.}
    \label{fig:slippage-utilization-cdf}
\end{figure}

Figure~\ref{fig:slippage-utilization-cdf} shows the cumulative distribution of slippage utilization among these sandwiches.
The distribution is concentrated near one: approximately 75\% of sandwiches with slippage data have a utilization of at least $0.9$, indicating that consuming most of the victim's slippage tolerance is common.
Lowering the threshold from $0.9$ to $0.8$ increased the retained fraction among these 733,206 sandwiches from $74.9\%$ to $82.5\%$, recovering an additional $7.6$ percentage points of attacks that still consumed at least $80\%$ of the available slippage tolerance.
We therefore include these cases, which remain consistent with substantial slippage exploitation, rather than restricting the dataset to attacks that nearly exhaust the tolerance.
At a threshold of $0.7$, the retained fraction increased further to $86.6\%$, an additional $4.1$ percentage points.
We use $0.8$ as a conservative threshold that retains a substantial fraction of detected sandwiches while requiring evidence that at least $80\%$ of the victim's slippage tolerance was consumed.
Together, this criterion retains 23,615 sandwiches without slippage protection and 605,148 sandwiches with slippage utilization of at least $0.8$, yielding 628,763 sandwiches in total.

%% file: sections/appendix_operator_id.tex
This section provides additional details on our operator identification procedure and the sensitivity of its key thresholds.
We provide the stop-word list used for metadata-based grouping and evaluate the thresholds used for staking-based grouping.

\subsection{Metadata-Based Grouping}
\label{app:operator-id-rules}

To reduce spurious matches when linking validators by name, we removed generic terms that provide little evidence of a shared operator.
The list includes common function words (e.g., ``by,'' ``the,'' and ``of''), Solana and staking terms (e.g., ``validator,'' ``staking,'' ``pool,'' and ``Solana''), and generic organization or business terms (e.g., ``group,'' ``capital,'' ``foundation,'' ``ventures,'' and ``services'').
We also removed commonly used ecosystem and infrastructure terms, such as ``DeFi,'' ``Web3,'' ``Jito,'' ``Firedancer,'' ``cloud,'' and ``protocol,'' as well as generic fee- and commission-related terms.
The complete list of 58 stop words is provided in \cref{tab:operator_stopwords}.

\begin{table}[ht]
    \centering
    \caption{Stop-word list used for validator-name grouping.}
    \label{tab:operator_stopwords}
    \small
    \begin{tabular}{llll}
        \toprule
        by & the & a & an \\
        and & of & for & in \\
        on & at & staking & stake \\
        validator & validators & node & nodes \\
        pool & solana & sol & crypto \\
        blockchain & testing & test & network \\
        team & labs & capital & fund \\
        finance & group & global & digital \\
        technologies & services & systems & solutions \\
        foundation & partners & ventures & cloud \\
        chain & protocol & defi & web3 \\
        dao & asset & assets & management \\
        epoch & mainnet & devnet & testnet \\
        firedancer & jito & commission & percent \\
        fee & zero & & \\
        \bottomrule
    \end{tabular}
\end{table}

\subsection{Staking-Based Grouping}
\label{app:staking-graph}

We construct a bipartite graph between stakers and validators, where an edge connects a staker to a validator if the staker accounts for more than 1\% of the validator's total stake.
After aggregating the graph across epochs, it contains 3,246 staker nodes and 766 validator nodes.
Within each epoch, the 1\% threshold removes more than 99.6\% of potential edges while retaining more than 86.6\% of delegated stake.
Thus, the threshold substantially reduces the graph size without discarding most of the stake represented in the graph.

For each connected component, we measured how much of the stakers' stake was allocated within the component and how much of the validators' stake came from stakers within the component.
We evaluated coverage thresholds from 60\% to 95\%.
As shown in Table~\ref{tab:operator-coverage}, the number of resulting staking-based groups ranges from 14 to 17 across the tested thresholds.
After combining these groups with the metadata-based groups, the number of multi-validator operators remains between 36 and 38.
At Epoch 998, the operator-level Nakamoto coefficient remains 9 under all tested thresholds.
We therefore use 70\% in our main analysis.

\begin{table}[ht]
    \centering
    \caption{Sensitivity of operator identification to the staking-graph coverage threshold.}
    \label{tab:operator-coverage}
    \small
    \begin{tabular}{cccc}
        \toprule
        \textbf{Coverage} &
        \textbf{Staking} &
        \textbf{Multi-validator} &
        \textbf{Nakamoto} \\
        \textbf{threshold} &
        \textbf{groups} &
        \textbf{operators} &
        \textbf{coefficient (epoch998)} \\
        \midrule
        60\% & 15 & 36 & 9 \\
        65\% & 17 & 38 & 9 \\
        70\% & 17 & 38 & 9 \\
        75\% & 16 & 38 & 9 \\
        80\% & 15 & 38 & 9 \\
        85\% & 14 & 37 & 9 \\
        90\% & 14 & 37 & 9 \\
        95\% & 14 & 37 & 9 \\
        \bottomrule
    \end{tabular}
\end{table}

%% file: sections/appendix_anom_block_persistence.tex
This section examines the persistence criteria used to identify anomalous block production.
We evaluate the minimum active-epoch requirement and the persistence threshold based on the fraction of active epochs exhibiting anomalous behavior.

\subsection{Minimum Active-Epoch Requirement}
Among the 807 validators with at least one active epoch, 52 have no more than five active epochs.
We exclude these validators because a small number of observations provides limited evidence for persistent behavior.
This removes only 6.4\% of the validators, while the remaining 755 validators have a median of 50 active epochs.
The requirement therefore has limited impact on the population considered for persistence analysis.

\subsection{Persistence Threshold}
\begin{figure}[t]
    \centering
    \begin{subfigure}[t]{0.49\linewidth}
        \centering
        \includegraphics[width=\linewidth]{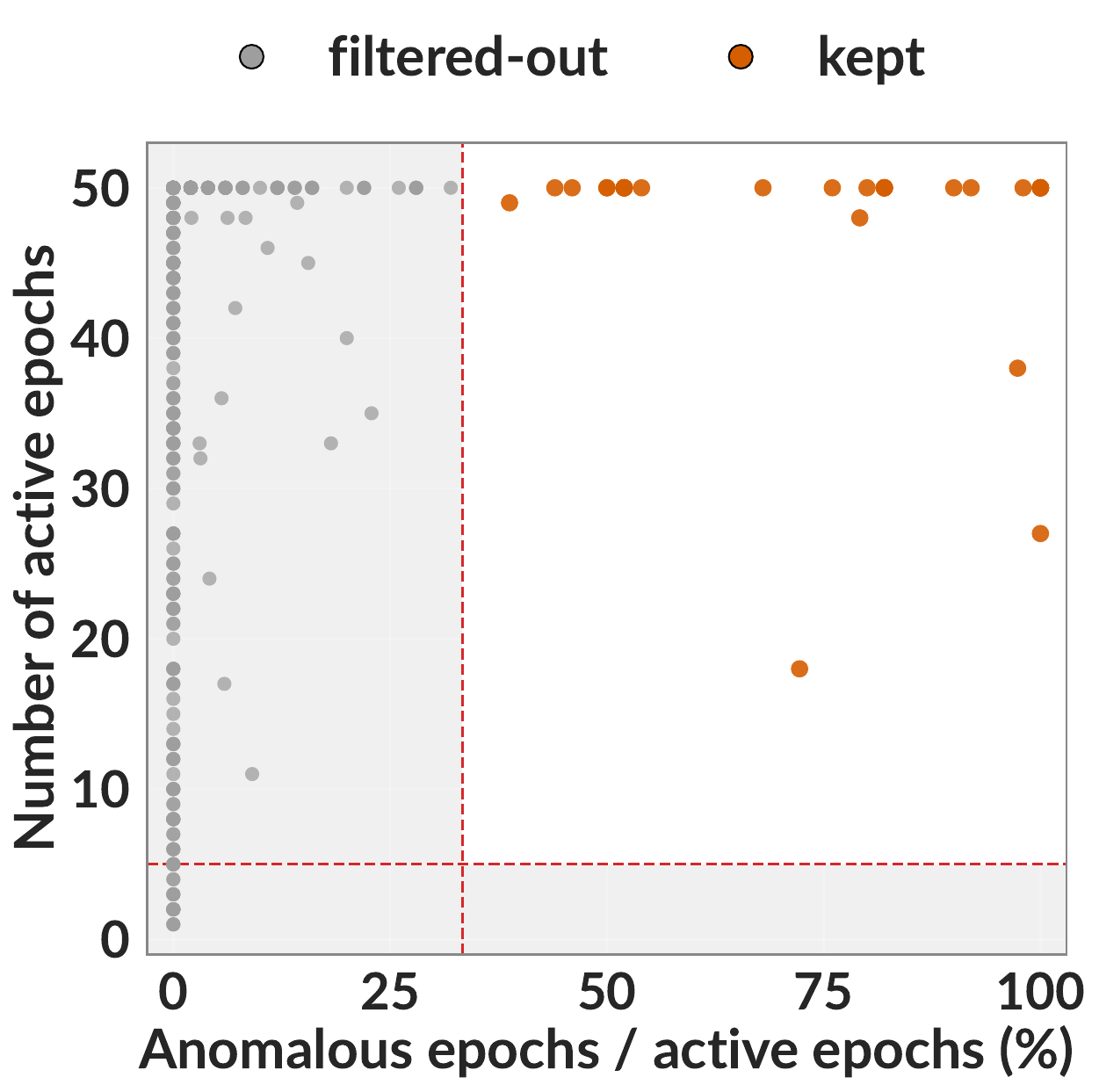}
        \caption{Slow slots.}
        \label{fig:slow-slot-persistence}
    \end{subfigure}
    \hfill
    \begin{subfigure}[t]{0.49\linewidth}
        \centering
        \includegraphics[width=\linewidth]{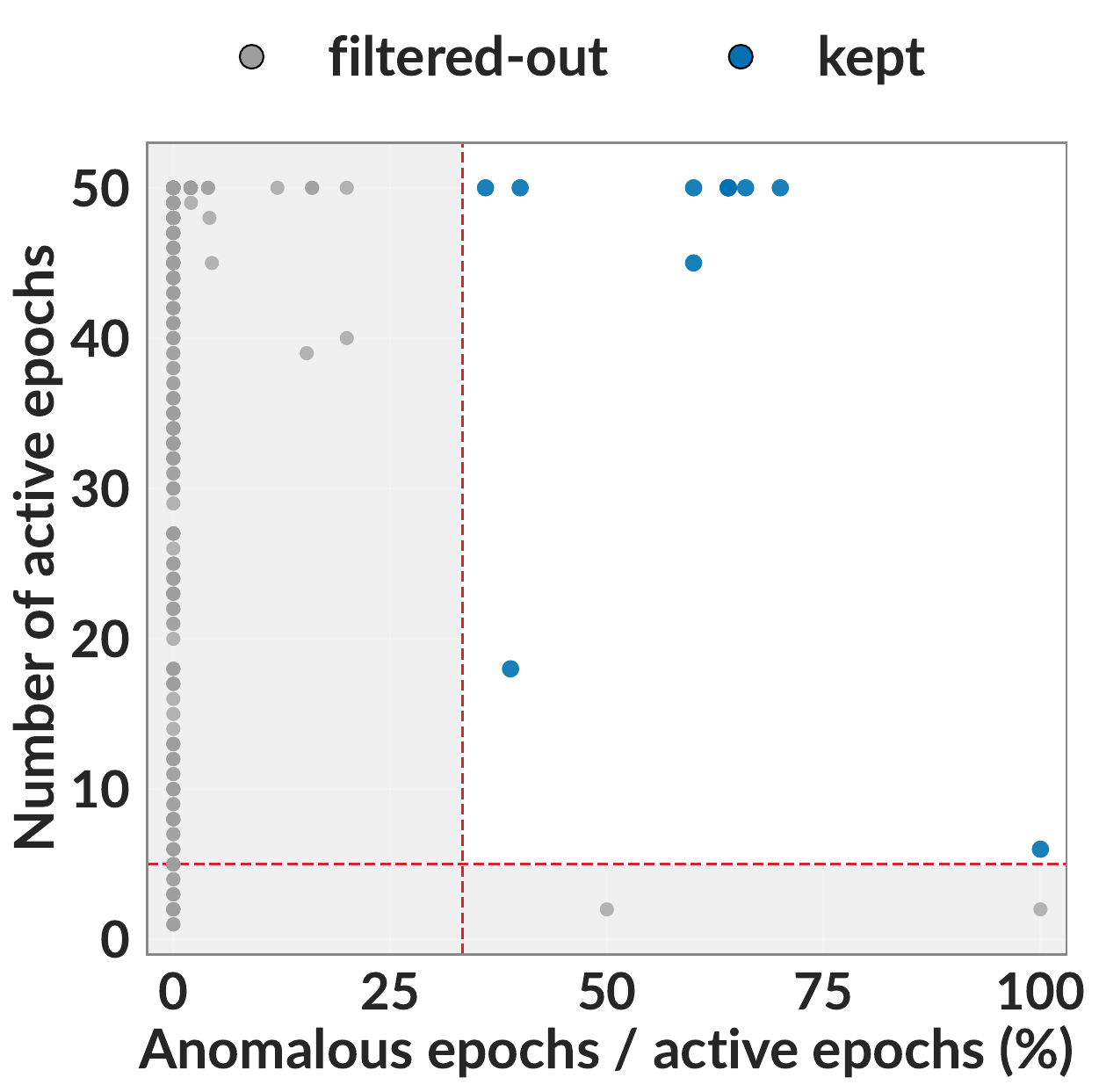}
        \caption{Late packing.}
        \label{fig:late-packing-persistence}
    \end{subfigure}
    \caption{Persistence of anomalous block production across active epochs.}
    \label{fig:block-persistence}
\end{figure}

We require anomalous behavior to occur in at least one third of a validator's active epochs to distinguish persistent behavior from isolated deviations.
The threshold requires anomalous behavior to recur across a substantial fraction of the observation period, while avoiding the stronger requirement that it occur in at least half of the active epochs.
A stricter threshold could exclude validators that adopt an anomalous strategy only during part of the observation period, for example because the behavior begins later or ceases before the end of our measurement period.
We therefore use one third as a moderate requirement that captures sustained behavior without requiring it to span most of the observation period.
We evaluated alternative thresholds of one quarter and one half to examine the sensitivity of our results to this choice.
The resulting distributions are shown in Figure~\ref{fig:block-persistence}, where most validators remain concentrated at low anomalous-epoch ratios, while the persistent cases occupy the higher-ratio region.
Under the one-third threshold, we identify 33 slow-slot validators and 12 late-packing validators.
Lowering the threshold to one quarter increases these numbers to 39 and 12, respectively, while raising it to one half reduces them to 27 and 8.

%% file: sections/appendix_persistence.tex
We use three thresholds to identify persistent sandwich activity.
We first require an overall observed-to-expected ratio of at least 1.5 across all epochs.
To evaluate persistence, we further require the per-epoch ratio to exceed 1.5 in at least one-third of the active epochs.
We evaluate the sensitivity of these thresholds below.

\subsection{Global Enrichment Threshold}
We evaluate the sensitivity of the overall enrichment threshold used as a minimum effect-size criterion.
Statistical significance alone can identify small but persistent deviations from the null expectation, particularly over a long observation period.
Without the enrichment threshold, additional validators satisfy both the significance and persistence criteria, but their median per-epoch excess is only 1.59 sandwiches in own windows and 1.05 in preceding windows, compared with 22.76 and 4.02 for the retained validators.
Their median total excess is also substantially smaller (82.1 vs. 1,278.1 sandwiches in own windows and 52.2 vs. 162.3 in preceding windows).
We therefore use the enrichment threshold to distinguish statistically detectable deviations from substantially elevated sandwich activity.

We further varied the overall enrichment threshold from 1.0 to 2.0.
For thresholds of 1.0, 1.2, 1.3, 1.5, and 2.0, the numbers of detected validators are 14, 14, 11, 7, and 6 in own windows and 22, 22, 21, 13, and 10 in preceding windows.
The corresponding numbers of attacker-validator pairs are 24, 24, 22, 13, and 5 in own windows, while all 16 preceding-window pairs remain unchanged.
Lower thresholds therefore mainly admit weaker associations, whereas increasing the threshold to 2.0 further removes associations with moderate enrichment.
Nevertheless, six of the seven own-window validators remain under the stricter 2.0 threshold, all preceding-window pairs remain unchanged, and the two \texttt{BfgMdL} associations underlying our self-dealing case remain stable across all tested thresholds.
Thus, while the threshold affects the weaker associations near the cutoff, the main findings examined in our subsequent analyses remain robust to this choice.

\subsection{Persistence Threshold}
\label{app:persistence-threshold}
\begin{figure}[t]
    \centering
    \begin{subfigure}[t]{0.48\columnwidth}
        \centering
        \includegraphics[width=\linewidth]{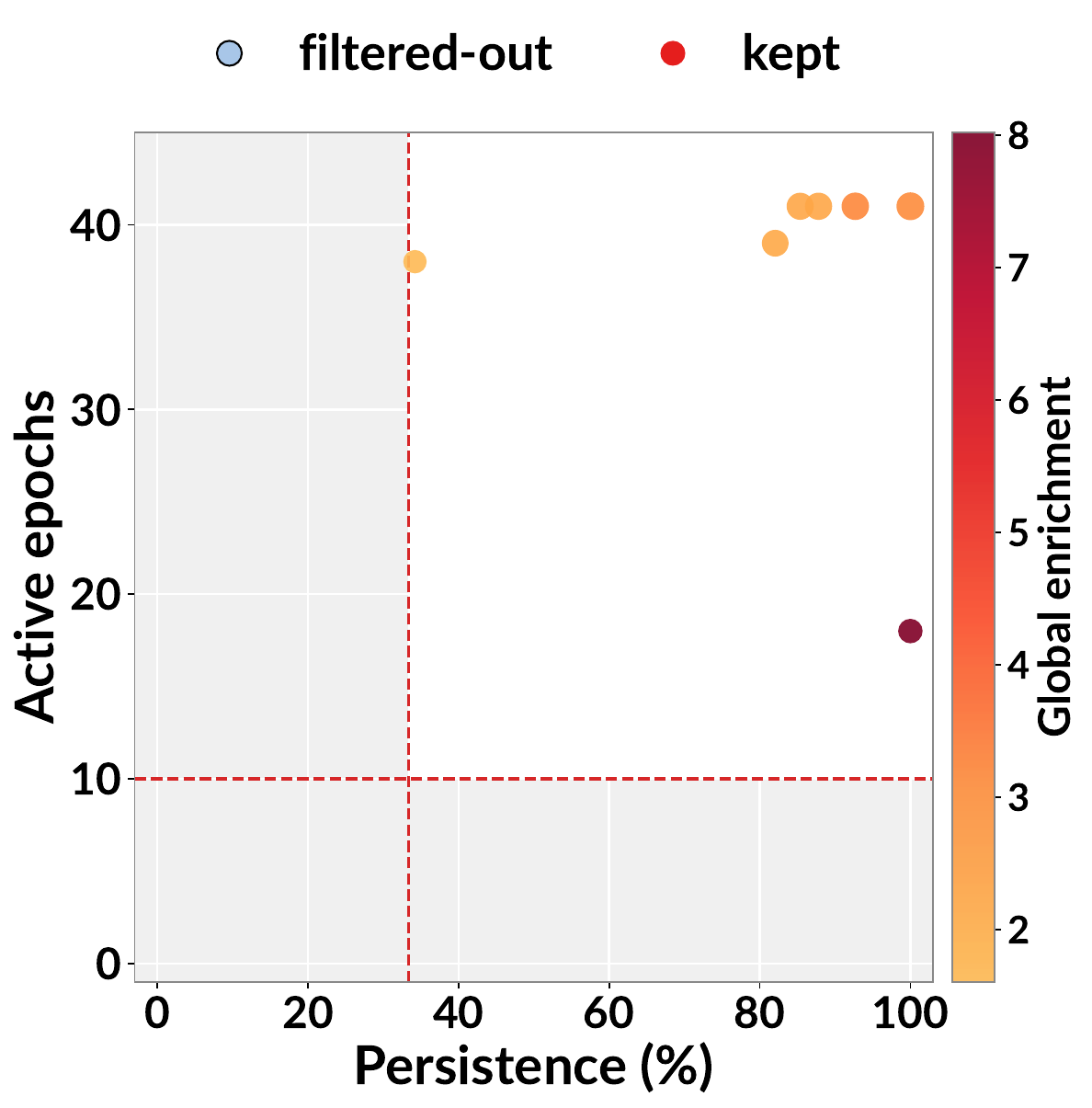}
        \caption{Own leader windows.}
        \label{fig:persistence-own}
    \end{subfigure}
    \hfill
    \begin{subfigure}[t]{0.48\columnwidth}
        \centering
        \includegraphics[width=\linewidth]{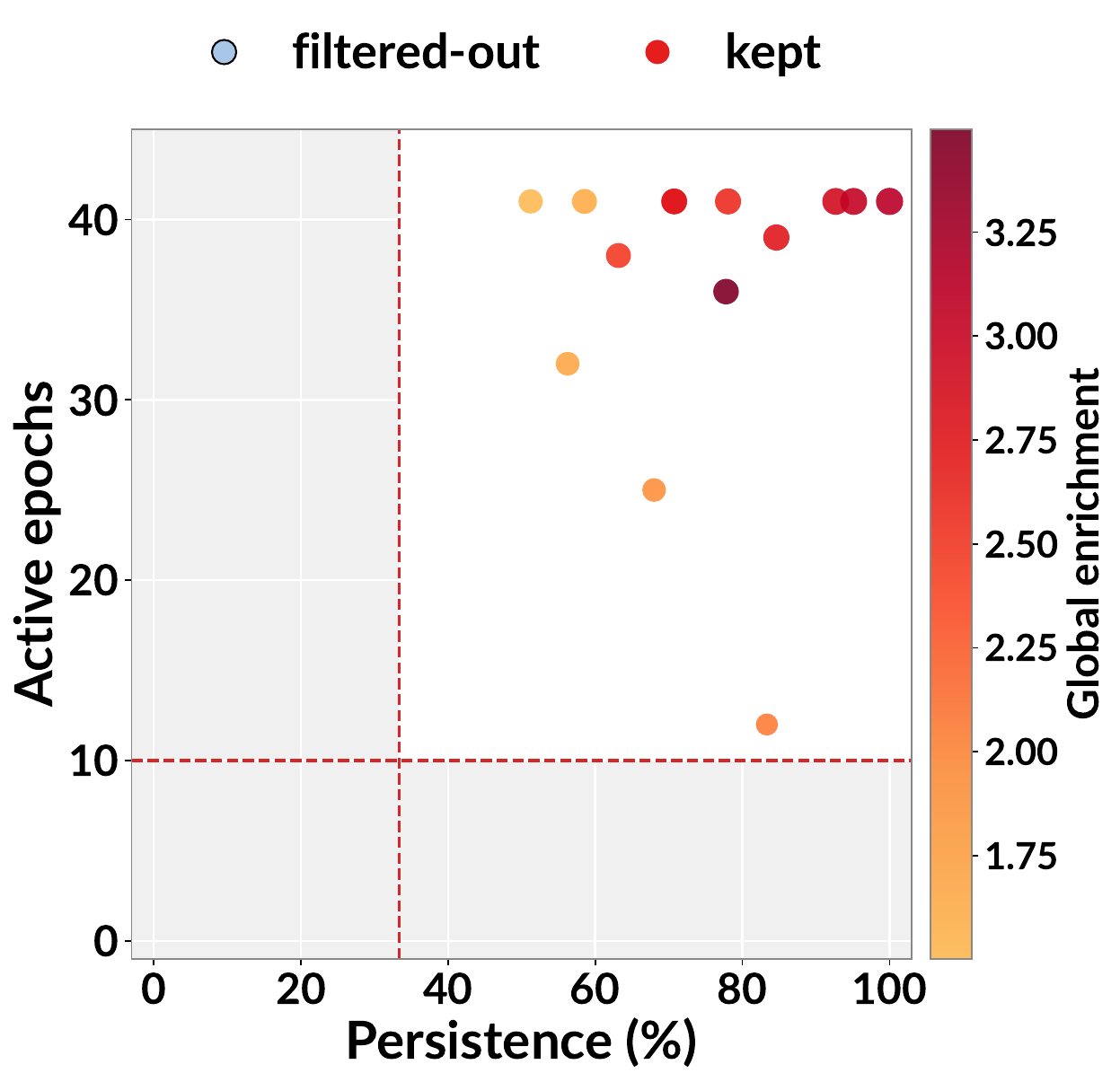}
        \caption{Preceding leader windows.}
        \label{fig:persistence-nb1}
    \end{subfigure}

    \vspace{0.5em}

    \begin{subfigure}[t]{0.48\columnwidth}
        \centering
        \includegraphics[width=\linewidth]{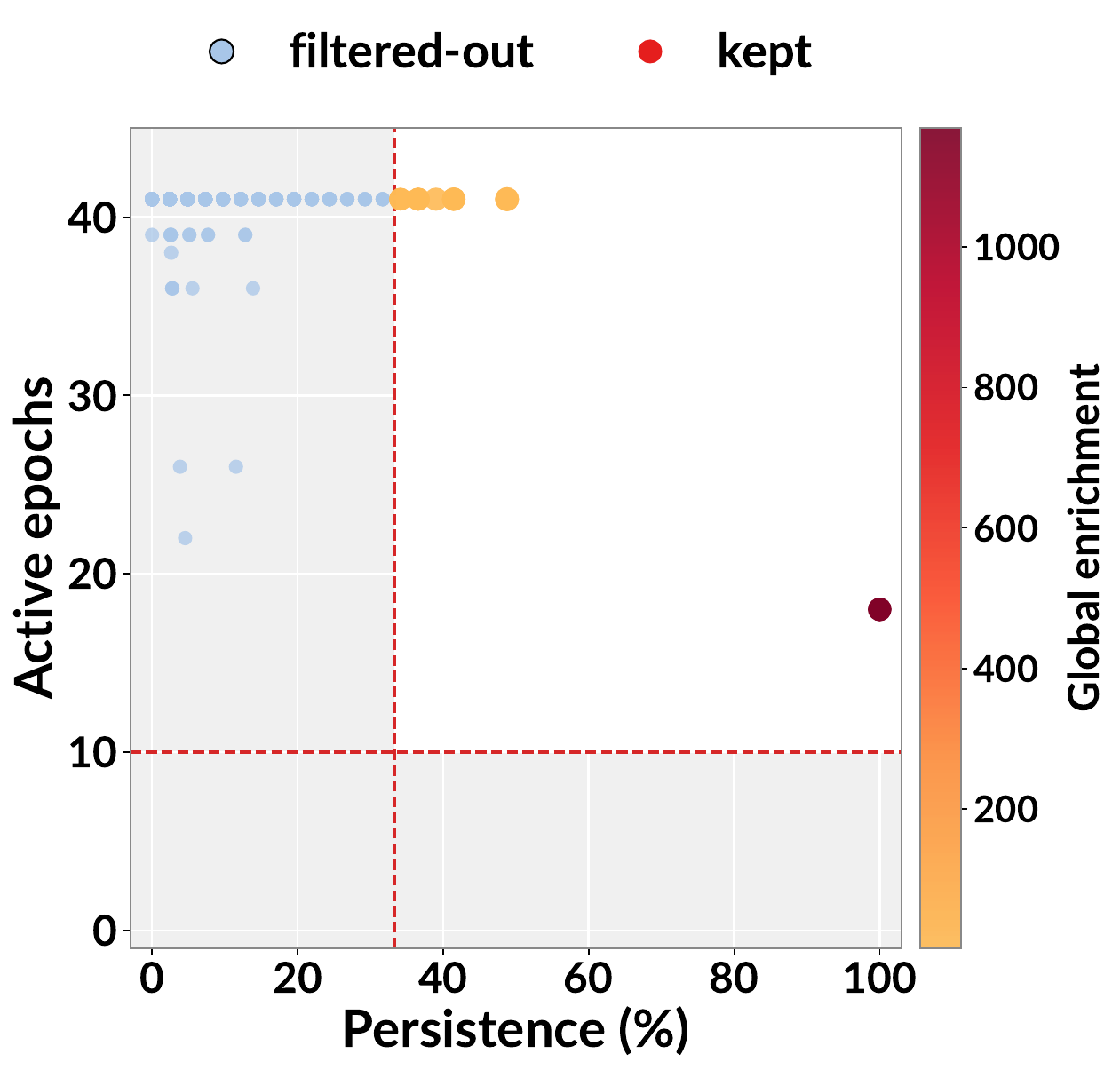}
        \caption{Own-window pairs.}
        \label{fig:persistence-own-pair}
    \end{subfigure}
    \hfill
    \begin{subfigure}[t]{0.48\columnwidth}
        \centering
        \includegraphics[width=\linewidth]{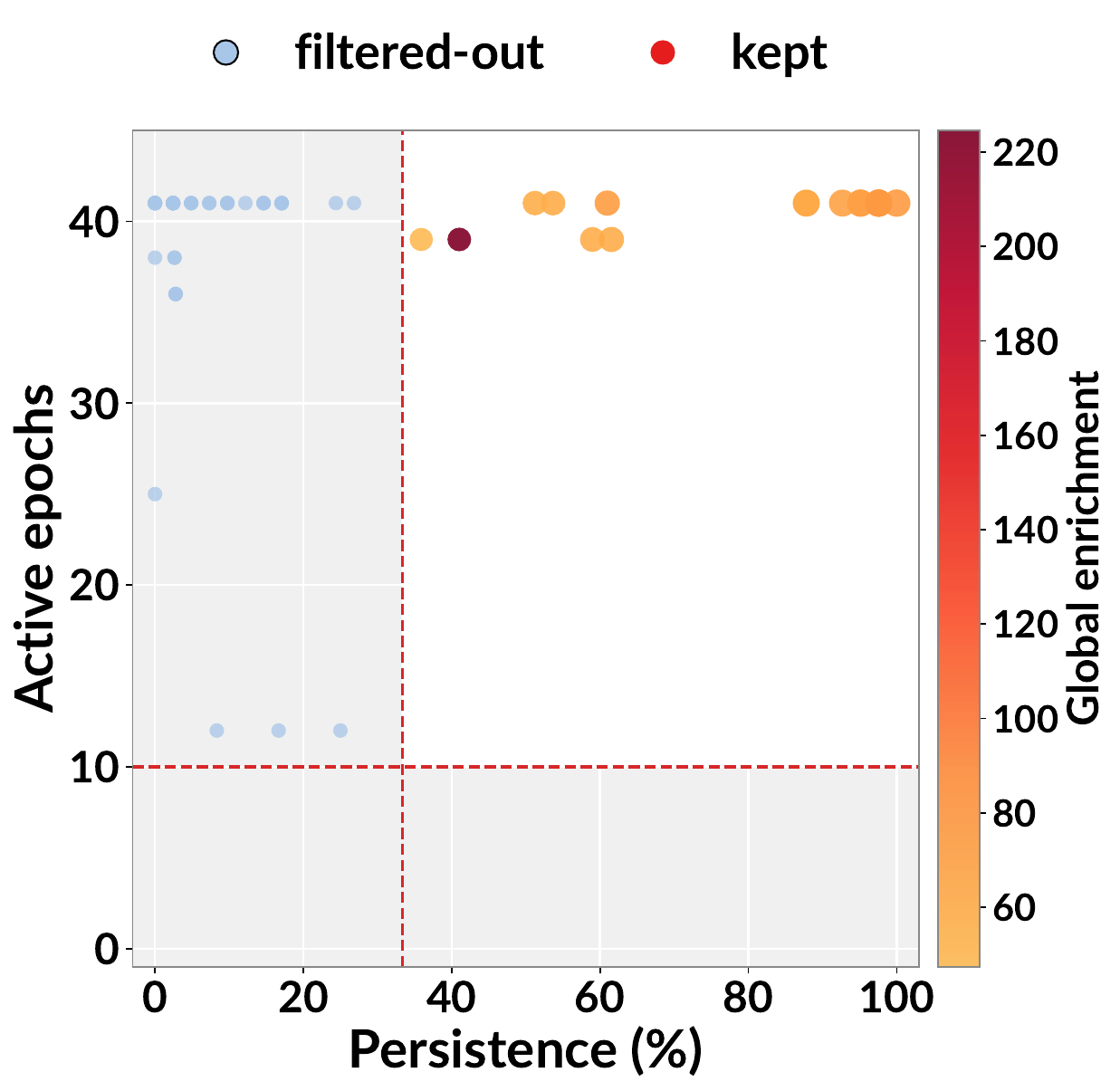}
        \caption{Preceding-window pairs.}
        \label{fig:persistence-nb1-pair}
    \end{subfigure}

    \caption{Persistence of sandwich activity across active epochs for validators and attacker-validator pairs.}
    \label{fig:persistence}
\end{figure}

Figures~\ref{fig:persistence-own}--\ref{fig:persistence-nb1-pair} show the relationship between persistence and the number of active epochs for validators and attacker-validator pairs in own and preceding leader windows.
For validators, all 7 validators associated with own leader windows and all 13 validators associated with preceding leader windows exceed the one-third threshold.
For attacker-validator pairs, 13 of 358 own-window pairs and 16 of 59 preceding-window pairs exceed the threshold.

Most pairs are clearly separated from the one-third threshold.
Four own-window pairs fall immediately below the threshold at 31.7\% (13 of 41 active epochs), while the lowest persistence among retained own-window pairs is 34.1\%.
For preceding-window pairs, the closest values below and above the threshold are 26.8\% and 35.9\%, respectively.
Thus, only a small number of own-window pairs lie close to the selected threshold.

\subsection{Per-epoch Enrichment Threshold}
We additionally evaluated the effect of reducing the per-epoch ratio threshold from 1.5 to 1.0 while keeping the persistence threshold at one-third.
The identified validators and preceding-window attacker-validator pairs remained unchanged.
The only substantial change occurred for own-window attacker-validator pairs, where 11 additional pairs satisfy the persistence criterion.
Among the 42 additional qualifying epochs, 98\% had an observed count exceeding the expectation by only 1–1.5 sandwiches.
For example, cases such as 3 observed versus 2.3 expected, 4 versus 2.8, and 7 versus 6.19 represent relatively small deviations that can arise from ordinary variation when the number of attacks in an epoch is small.
Using a ratio of 1.5 therefore avoids treating such small per-epoch deviations as evidence of anomalous sandwich activity.

%% file: sections/appendix_geo_infra.tex
The geographic distributions reported in this section are based on the validator set at Epoch 998.
Table~\ref{tab:country-distribution} reports the geographic distribution of validator stake across countries.
Germany, the United States, and the Netherlands account for 26.6\%, 22.7\%, and 17.5\% of total stake, respectively, together accounting for 66.8\%.
These countries also host 154, 162, and 98 validators, respectively, showing that both stake and validators are concentrated in a small number of countries.

At the city level, Frankfurt am Main and Amsterdam account for 22.0\% and 17.0\% of total stake, respectively, for a combined 39.0\%, and host 117 and 82 validators.
Other major locations include London with 5.8\% of stake, Singapore with 4.7\%, and Šiauliai with 4.6\%.
Overall, the geographic distribution shows substantial concentration at both the country and city levels.

\begin{table}[ht]
\centering
\caption{Top five countries by validator stake.}
\label{tab:country-distribution}
\begin{tabular}{lrrr}
\toprule
Country & Stake (SOL) & Stake Share & Validators \\
\midrule
Germany         & 114,175,800 & 26.6\% & 154 \\
United States   &  97,605,170 & 22.7\% & 162 \\
The Netherlands &  75,373,560 & 17.5\% &  98 \\
United Kingdom  &  25,775,060 &  6.0\% &  30 \\
Japan           &  23,580,470 &  5.5\% &  63 \\
\bottomrule
\end{tabular}
\end{table}

\begin{table}[ht]
\centering
\caption{Top five cities by validator stake.}
\label{tab:city-distribution}
\begin{tabular}{lrrr}
\toprule
City & Stake (SOL) & Stake Share & Validators \\
\midrule
Frankfurt am Main & 94,425,820 & 22.0\% & 117 \\
Amsterdam         & 72,982,660 & 17.0\% &  82 \\
London            & 24,838,330 &  5.8\% &  25 \\
Singapore         & 19,982,310 &  4.7\% &  52 \\
Šiauliai          & 19,748,450 &  4.6\% &  23 \\
\bottomrule
\end{tabular}
\end{table}

%% file: sections/appendix_address_mapping.tex
This section provides the full on-chain addresses corresponding to the validator and attacker abbreviations used throughout the paper.

\subsection{Validators}
\label{app:address-validators}

Table~\ref{tab:addr-validators} lists the full vote and identity account addresses of validators referenced by abbreviation in the paper.
Because validator identity accounts can change over time, multiple identity accounts are listed where applicable.

\begin{table*}[t]
\centering
\caption{Validator abbreviations and full addresses.}
\label{tab:addr-validators}
\scriptsize
\begin{tabular}{@{}lp{6.5cm}p{7cm}@{}}
\toprule
\textbf{Abbrev.} & \textbf{Vote account} & \textbf{Identity account(s)} \\
\midrule
\texttt{BfgMdL} & \texttt{\seqsplit{BT8LZUvQVwFHRGw2Dwv7UeqDUq7btfjegLpuz5bwgziD}} & 
                    \makecell[{{l}}]{
                        \texttt{\seqsplit{8BwV97uHgQEFYGVhMxcrUuNZ7rzhpiiHJNAThvCX4zv3}}\\
                        \texttt{\seqsplit{GPt2TFT3bNXSEXqsjdreW9eryC1opPUw3iah9VeW1xYn}}\\
                        \texttt{\seqsplit{6k8XrwBQhS3LcMGDte72JbBCXH6VGWqpPDJm5Z8w9Aty}}\\
                        \texttt{\seqsplit{FimxwskHym6UxYbPyTNovPKqnaHnUuSDDXangz7ysUmQ}}\\
                        \texttt{\seqsplit{EQeqPLb2K12vJKVuSoemdwKstxUYub5fzzHSQew4ggMg}}\\
                        \texttt{\seqsplit{8f8ictfTPjKtJcn8Av8jfqh7uvU3UbDtsreADQTbB1No}}\\
                        \texttt{\seqsplit{7pnQN2YLCzVr94XHEwC6dCJpBLANhad4sbXwsZMbPnF3}}\\
                        \texttt{\seqsplit{BfgMdL4FaNHp5zZpD7WMYG5sZUrCWQPEjXDwWS7M5q3F}}\\
                    } \\
\texttt{BiGcsi} & \texttt{\seqsplit{G8hvpQDLe7hGgYtWYt4TJJEbGbgLFCBJYiMi9pMD9Kk2}} & \texttt{\seqsplit{BiGcsiuFCLuiTzXoQgfLdge9sfpwr55YzdT8Kp7bCXmS}} \\
\texttt{DWvDTS} & \texttt{\seqsplit{FKsC411dik9ktS6xPADxs4Fk2SCENvAiuccQHLAPndvk}} & \texttt{\seqsplit{DWvDTSh3qfn88UoQTEKRV2JnLt5jtJAVoiCo3ivtMwXP}} \\
\texttt{G1bLKf} & \texttt{\seqsplit{xBLpiTwufjcuFCjbk4aCmFy7HUY5D9xy8L1EX2rBwmC}} & \texttt{\seqsplit{G1bLKfyNm7zsmmYEL9dyxBvMtxpFcwy2s84bHDj2ZFUY}} \\
\texttt{8ZQg3K} & \texttt{\seqsplit{7qTwituXJJ5dtUwBZXjMNgtAyXJbx3X8V4B9gXFRjK9d}} & \texttt{\seqsplit{8ZQg3K1V1Z2BVJkjmnxpi43WKhjPGXphzu5QmBkJibSP}} \\
\texttt{6vG7fg} & \texttt{\seqsplit{7sBYPueerpq3kKjmuimJkGr7jmiM8ZZ74pXPMEcBSxo5}} & \texttt{\seqsplit{6vG7fgweSfvY7JRViG4HwKgV9u6JKhMpf2bqr6TKNjUW}} \\
\texttt{8a4juh} & \texttt{\seqsplit{5cwxevV9u1poNgfc1tKxMfEGX4oKt1DZNSHg48Umubm3}} & \texttt{\seqsplit{8a4juhtQScHcXPAcqVF3otxLMqxZMDALcE3FEVGBnKu8}} \\
\texttt{8cqck8} & \texttt{\seqsplit{D3wscqsBCJGFzzoB7dB7wQfJzSEFVzu8Rxugfnfk7rdm}} & \texttt{\seqsplit{8cqck84coxk8TGXYBD95QosKCEA6fKwXLevcEv3oGmu8}} \\
\texttt{E5UXkz} & \texttt{\seqsplit{Ec55BotYhWgC3xRmZ2UpuJvyySwxZeUrvEDPrxxG7r9B}} & \texttt{\seqsplit{E5UXkzUxqEXpeDf3WsrMZHTs2ZSSBpAz7G4hpGwgRGDT}} \\
\texttt{HLXxkm} & \texttt{\seqsplit{HLXktVmNFeELB5uL5nrpP4WL7jyi3TMyekxASVjDhZ1t}} & \texttt{\seqsplit{HLXxkmjb47spcmbbKi3UCfZ2qmFY29t8MN562AEmh2Qh}} \\
\texttt{Bi9kKN} & \texttt{\seqsplit{ADoJoWDcMS7HVW8cMu5GRvy3FBm3RG5bEWQi74YRnwKt}} & \texttt{\seqsplit{Bi9kKNxfW2XqgCmLcuhHt6A3x55GuAGmrVZxRHLyVoQ4}} \\
\texttt{EXckih} & \texttt{\seqsplit{CMPxjQDTDyXKh3ZsKP7HLwi3tvgSVpFtLJYMxbeNZE68}} & \texttt{\seqsplit{EXckihF3qmguH5znjhfzLvHsbk2E3nEW2DqNh4MMnDMm}} \\
\texttt{84gC25} & \texttt{\seqsplit{FpTQXdt7NjYsJWXaE9UgG2yPUshoFiW3nzXbXKz1CjKh}} & \texttt{\seqsplit{84gC25fbFKYueR9WEfreUysk1n3ZFxLFDDjbyqeqGpoW}} \\
\texttt{4mtXJ5} & \texttt{\seqsplit{94qeNkhspb7DjuqNPcGUgVcnnsNuibGYuqNTvm9FnX9m}} & \texttt{\seqsplit{4mtXJ5pUcMMB4t8cLbi7zfDJCHfYLRrQb4qSLmh57sKL}} \\
\texttt{HDxxzx} & \texttt{\seqsplit{2jkDvfq8NsUWKyZKvgAb8HphR1UmeTpVJjr76Z2EsF3E}} & \texttt{\seqsplit{HDxxzxzHnkGTQLGN1DpVvByiNapmrjztt7C7xzhnrqTn}} \\
\bottomrule
\end{tabular}
\end{table*}

\subsection{Attackers}
\label{app:address-attackers}

Table~\ref{tab:addr-attackers} lists the signer addresses of the ten attackers with persistent associations with validators.
The abbreviation corresponds to one signer address within each attacker entity; all signer accounts grouped into the same entity are listed, with the total count given in \# Signers.

\begin{table*}[t]
\centering
\caption{Attacker abbreviations and signer clusters.}
\label{tab:addr-attackers}
\scriptsize
\begin{tabular}{@{}lcp{14cm}@{}}
\toprule
\textbf{Abbrev.} & \textbf{\# Signers} & \textbf{Signer address(es)} \\
\midrule
\texttt{KKKzQm} & 1 & \texttt{\seqsplit{KKKzQmS38mSxHu7AaasGghGgVqoEt2DS8M5AcBMVK3j}} \\
\texttt{HwGqFn} & 1 & \texttt{\seqsplit{HwGqFnPY6H2sGFoDUMYqr63geoR6Tb8yrfnKGLMnARzj}} \\
\texttt{7nCRbe} & 1 & \texttt{\seqsplit{7nCRbePZDbVyybQjZx5qXFh4NnBadVNSV13Djef6z7R2}} \\
\texttt{7CtW3v} & 1 & \texttt{\seqsplit{7CtW3vMTyNm9u8ByWWoTjGg7XYZteUjYwjEevHypVHb4}} \\
\texttt{HqXf7B} & 1 & \texttt{\seqsplit{HqXf7BH8F35yyZnRrCMgGgj2yWUqdr8nGvH7ZC9xW1HB}} \\
\texttt{6LL3fq} & 2 & \texttt{\seqsplit{6LL3fqD5sHZRthyrUqeRfz8iEV7E3XSL1SQzFHJGLCcF}}\quad\texttt{\seqsplit{F4qeu5kVdwepwsY1JwSHQ56G5wPJ11bpPKGeewbujDRK}} \\
\texttt{fGyU4Q} & 1 & \texttt{\seqsplit{fGyU4QNAjZTHoouyzXXYWkRK4tDgcb893v3oDuVRYpj}} \\
\texttt{Hd5wMo} & 1 & \texttt{\seqsplit{Hd5wMoiypHWRQmkus5SHu6ECH27fXVqkhg3d5rGhvLAL}} \\
\texttt{C2f5Gu} & 43 &
                    \makecell[{{l}}]{
                        \texttt{\seqsplit{C2f5Gu3NK3dQL2Ud3bDr2HsSmRc7SoxyQvSonSV8EvqJ}}\quad\texttt{\seqsplit{94iQuYjVgTwGXxtM7ywfpzfLvx3gN4oQRuc9osRE2pEm}}\\
                        \texttt{\seqsplit{Hxx7SFc1iiZwDnAhsWvar7SiAkPot59gpRoKgvTwJGBH}}\quad\texttt{\seqsplit{CfJ1fjJCRNDNEzgawEwB4e4D1QnnSn7SAz8Dq9BhgCtH}}\\
                        \texttt{\seqsplit{sexdaHGyH9bgk6k69hFjxr7Jc2wexodLk2NCx3oP1ei}}\quad\texttt{\seqsplit{6cXDbYDnsfF2fqojQ1S1r9tLxLX6CveKoGNwQxYb2yk1}}\\
                        \texttt{\seqsplit{5YmRiY7PNqEtGoaH2dawbe9VwK9WquYcaMuoLAsjGunY}}\quad\texttt{\seqsplit{8ETEPYVuyqunoVePKh7ibuofxShsifSKLtFjre8aUPNt}}\\
                        \texttt{\seqsplit{DsDNsKBC2Tq14jHbnf44wrkccFP4Vj8Zg7pmaSDyBQ36}}\quad\texttt{\seqsplit{56amEQexhMn836M7rfhJrgZcWRPyzVAuYU5tDVBa6tc8}}\\
                        \texttt{\seqsplit{J13sL5ZN94h95yxZmmmAeAbEUKDn2RsmBesjJdRG5f4h}}\quad\texttt{\seqsplit{FQLp84WtDjRgBeh48n7XYKKLaXdPj5ZJgXM4m34VZfPh}}\\
                        \texttt{\seqsplit{PFBm5qRKp61T7t79uNdHAECVbYyyfDAjzwZQQ9RnEAT}}\quad\texttt{\seqsplit{ABPjc9w5531w1xFsqnxXdJmYRe7sKrfik7kq56SMPjxB}}\\
                        \texttt{\seqsplit{FhrbWKP21CTRvpkqn1a9py3j1xWpzhvAR3kjfXy8gxW8}}\quad\texttt{\seqsplit{GAweryRTdkhXeVDSvoJFsEb7HL1cyk4txSUf3g2Bk8hW}}\\
                        \texttt{\seqsplit{2LPu42UhpkpDWszsRL2k2uQA8KeWCkPmWo5iCyEPfebu}}\quad\texttt{\seqsplit{2QsBK9qJkDtwL5pbyUVutVHowJAi9b8E58mMYDE5ErV3}}\\
                        \texttt{\seqsplit{4GxwwpcaThLiK9sw9PYqVMmj9DvE4UZYk2J5oje93RKa}}\quad\texttt{\seqsplit{AM5Xq6F9tE2bM2PjGpybdy5mddMFAvHyKkUG4FXjAfEu}}\\
                        \texttt{\seqsplit{DAHwazsHawg89b6NqFq7DMXk5jmBZGnjcPFGQXbUxC38}}\quad\texttt{\seqsplit{BYxQ6deZy7bx7T24jJWG1zt96CeSou2ndonPpvUDL3gR}}\\
                        \texttt{\seqsplit{4BBkM5zyi43pKEyUbSyQfYpDZKjwdQLAYWFhpQJYAxkG}}\quad\texttt{\seqsplit{5tyjHAGYTKCtrM6EUB5Hy3nDffdQaANLjhQXoH4Lbxm4}}\\
                        \texttt{\seqsplit{DU1m1TFr1JCLSKyHRWfoNKZxmBFAGvCohh26U1rm2qEX}}\quad\texttt{\seqsplit{DH6ZigvFdkQHveLqy8gkG8qD1LxanVz3qBmsbFy7Q6dG}}\\
                        \texttt{\seqsplit{5eFKdh2zuQiVgkCyBEnFHVrDgxQfWmW6PyasuRZdWmr3}}\quad\texttt{\seqsplit{8hr3H1rqjcmZ7riY9HyBL1EYQrpy7Kq1KMBn3EJtkuGL}}\\
                        \texttt{\seqsplit{H3fXFiGDbNNDDc1sMB81rcnK7tqxJX82r5HhfCj92hsw}}\quad\texttt{\seqsplit{CXuMEn6UgQy27UsDyfdDZSzd7oNDBKAZUG59dxnFVJAs}}\\
                        \texttt{\seqsplit{GpNvcEVA5KCGCB9FtNLBqBS4fwWkDJSHrx7Cbzr5wnBo}}\quad\texttt{\seqsplit{FP26MLDtTsp95UmDkA4SoRM4T5oqwKXkThS9n3msCAd}}\\
                        \texttt{\seqsplit{3jzfjR6Kb53mWJNEoXzC49cYyTD2ChCWBy1QVQDSSA2a}}\quad\texttt{\seqsplit{DWzZL8UGPo7vBdZDAg6KiczD3nHeGkFmNmycfmAjzSe6}}\\
                        \texttt{\seqsplit{J7Le4dTnhS1h9R6ndfQToXXnQwUpbVbR7aeH51WX8XGz}}\quad\texttt{\seqsplit{JDQeYyvZ5riak87cAW2c1x7Zy9nSZbT1z2Rmn8EU9nr8}}\\
                        \texttt{\seqsplit{CcftYSmD3ZvB9Bqd6ZNXSwiZuP127hD5vJ4oUe2NevH4}}\quad\texttt{\seqsplit{JD6rVaerbyz6wjQ433nrw6bFTgFrp46MiYmi8EtUAfsG}}\\
                        \texttt{\seqsplit{3DjSgyUqXznF6w7bh3iQt8YNXnebirnqYx529GdgZgbX}}\quad\texttt{\seqsplit{Luckywzbt7nYBhmEZLnzqAsQmRE8bMmgyduxsP5kktR}}\\
                        \texttt{\seqsplit{FePyVnttxm1raRUGSAbYJCRwr5BH72MBurt2dRaxvjGb}}\quad\texttt{\seqsplit{BGcaPxBq6Y2tLWcLsW8fkxg8b3RcuRBBYoCeRZG5fPMD}}\\
                        \texttt{\seqsplit{WARqv4NderMY7wJnFh3C527BSwkWRKoNrXFiMdZ4bBT}}
                    } \\
\texttt{E45YLW} & 1 & \texttt{\seqsplit{E45YLW6LV2GdvPu4HgpBMZF4veGmUqbK6hs2W3ykx2s1}} \\
\bottomrule
\end{tabular}
\end{table*}